\documentclass[11pt]{article}

\usepackage{amsmath, amssymb, amsthm, booktabs}
\usepackage[margin=1in]{geometry}
\usepackage[authoryear,round]{natbib}
\usepackage[hidelinks]{hyperref}
\usepackage{tikz}
\usepackage{pgfplots}
\pgfplotsset{compat=1.16}
\usetikzlibrary{arrows.meta}

\newtheorem{theorem}{Theorem}
\newtheorem{proposition}{Proposition}

\theoremstyle{definition}
\newtheorem{definition}{Definition}
\newtheorem{remark}{Remark}

\title{Inequality on the Circle:\\
A Bounded Gini for All Incomes}
\author{%
Lidia Ceriani\thanks{Corresponding author. Email: \texttt{lidia.ceriani@univr.it}. ORCID: \href{https://orcid.org/0000-0002-0372-6072}{0000-0002-0372-6072}.}\\[2pt]
\small Department of Economics, University of Verona\\
\small Via Cantarane 24, 37129 Verona, Italy
}
\date{December 2026}

\begin{document}

\maketitle

\begin{abstract}
Inequality measures either read a monetary gap identically wherever it falls, as the Gini coefficient does, or locate their sensitivity by the mean and an aversion parameter, as welfare-based indices do, and many are undefined once incomes or net worth turn negative. This paper measures the inequality of welfare positions rather than of incomes. Incomes are scaled by an institutional threshold and mapped onto a circle by stereographic projection; inequality is the average arc distance between positions, normalised by the largest value a population can attain. The circular Gini is bounded for all incomes, positive or negative, because that normalising constant is fixed by the geometry rather than the mean. It is jointly scale-invariant in income and threshold, satisfies the Pigou--Dalton principle in welfare positions, and admits inference without moment conditions. An empirical application to LIS, LWS, and CPS data illustrates the properties of the index.
\end{abstract}



\section{Introduction}

Institutions judge incomes against external standards: a poverty line, a subsistence minimum, a means-test cutoff. The measures used to summarise inequality do not. The Gini coefficient aggregates monetary gaps with no regard for their location, so a difference that spans the subsistence line enters as an equal difference between two large fortunes; the Atkinson and generalised-entropy indices do respond to where a difference occurs, but the location of their sensitivity is fixed by the distribution under study, through its mean and a curvature parameter of the analyst's choosing, and shifts whenever the distribution is rescaled. Signed observations raise a second difficulty. Business losses, debts and underwater mortgages are a routine feature of income and wealth data, not an error to be cleaned away before measurement begins, yet they break the normalisation of the Gini and lie outside the domain on which the Atkinson indices, the mean logarithmic deviation and the Theil index are defined.

The literature offers three responses, and each secures one of the two properties at the expense of the other. The first repairs the Gini's normalisation so that its range survives negative values \citep{chen_tsaur_rhai_1982,berrebi_silber_1985,raffinetti_2015,lee_suh_2025}. The metric stays monetary, so the location of a gap still does not matter, and the corrected range depends on the sample, so the normalisation changes from one dataset to the next. The second transforms income before measuring it. The logarithm is the classical choice and excludes non-positive values; the inverse hyperbolic sine, now standard in the wealth literature \citep{burbidge_magee_robb_1988,pence_2006}, and the log-like map of \citet{ravallion_2017}, proposed for inequality measurement with non-positive values, admit them. But these transforms are unbounded, so the mean of transformed values reappears in the normalisation and can be small or negative, and their curvature is placed by the unit in which income happens to be recorded, not by any economic quantity \citep{bellemare_wichman_2020,aihounton_henningsen_2021,chen_roth_2024}: the standard Gini coefficient of the transformed values changes when the same data are recorded in thousands instead of units (Section~\ref{sec:comparison}). The third response is welfare-based. The Atkinson family, and the transfer-sensitive measures of Kolm \citeyearpar{kolm_1976b} and Shorrocks and Foster \citeyearpar{shorrocks_foster_1987}, do register where a gap occurs, but relative to the mean and through an aversion parameter, and the Atkinson indices, the mean logarithmic deviation and the Theil index are undefined at negative values; the threshold-relative prosperity gap of \citet{kraay_et_al_2023}, the closest recent relative of the present proposal, is homogeneous jointly in income and threshold and transfer-sensitive, but diverges as income approaches zero and must bottom-code the data before it can be computed. What no existing measure combines is an external welfare calibration, a domain that includes negative values, a bounded welfare scale and a normalisation that is free of the data; the Gini of a threshold-scaled inverse hyperbolic sine, examined in Section~\ref{sec:comparison}, has the first two and neither of the last two.

This paper takes a fourth route. The threshold is built into the geometry of the welfare space, and the object measured is the dispersion of welfare positions. The construction makes one choice, the welfare space; the index is then the Gini mean difference in that space, with the Gini's own rank weights and a normalisation fixed by the geometry, and every property below is a consequence of that choice, as are its departures from the standard axiomatics. Incomes are normalised by the threshold, $u = y/z$, and the normalised line is mapped to the unit circle by stereographic projection from the North pole, so that $y = 0$ goes to the South pole, $y = \pm z$ to the East and West points, and $y \to \pm\infty$ to the North pole, which is the image of no real income and is excluded; an income $y$ occupies the angular position $\theta = 2\arctan(y/z)$ on the circle. On the punctured circle the unique arc avoiding the pole is the geodesic joining any two incomes; for incomes of opposite sign it passes through the South pole, so two extreme incomes on opposite sides lie close to the supremum distance $2\pi$. The inequality index is the normalised average of pairwise geodesic distances.

The circle is the construction that produces the scale. Section~\ref{sec:foundations} shows that any bounded order-preserving scale on the real line must compress both tails, so some attenuation of extreme values is forced; boundedness, the sign-specific bound below and moment-free inference then follow from any bounded scale, and Section~\ref{sec:empirical} finds that four alternatives calibrated in the same way rank countries and states almost identically. What the arctangent scale contributes is the particular profile. It is the arc-length coordinate of the standard identification of the line with the punctured circle; its sensitivity halves exactly at the threshold, which gives $z$ an intrinsic meaning on the scale, the income at which discriminating power has fallen to half its maximum, and divides the positive-income arc into two pieces of equal length; and its tails decay polynomially, so heavy-tailed wealth data are compressed rather than truncated. The measure's properties follow. Distances on the circle are bounded and the index is normalised by the largest population-average distance the welfare space permits, so it lies in $[0,1)$ with no mean in the denominator; on data of a single sign it lies below one half, and a value above one half can arise only from polarisation across zero (Proposition~\ref{prop:signbound}). The projection covers the whole real line, so negative achievements enter with no truncation or replacement. The index is an average of absolute differences in welfare positions, so it satisfies the Pigou--Dalton principle in those positions but not in money: a progressive monetary transfer across the median rank never raises it, but one confined to one side of the median can, when the donor sits where the scale is nearly flat and the recipient where it is steep, so the index is not Lorenz-consistent in income space (Proposition~\ref{prop:monetary}), as the variance of logarithms is not. The same concavity makes the location of a gap matter: a companion note \citep{ceriani_note} shows that on non-negative incomes the circular Gini strictly increases, at every threshold, under equal-span composite transfers that straddle the median, to which the Gini coefficient is exactly invariant.

The threshold calibration removes scale invariance in income alone. The measure is jointly scale-invariant in the pair $(y, z)$, which is the invariance appropriate to a welfare-theoretic measure whose values are meant to be comparable across institutional contexts only when those contexts share a comparable threshold, and it makes the index unit-consistent in the sense of \citet{zheng_2007} whenever the threshold is denominated in the same units as income. Nothing happens at $z$ itself (Section~\ref{sec:foundations}): the threshold is the unit of the scale, and it is called a threshold because the unit is chosen institutionally, as a poverty line or an eligibility cutoff. Section~\ref{sec:empirical} applies the index to the income-to-needs ratio of the Current Population Survey, family income divided by the family's official poverty threshold, so that the unit of the scale is the official United States poverty standard. The paper also gives inference from the index's U-statistic structure that requires no moment conditions, and, since applications use survey weights and often an estimated threshold, a design-based standard error is demonstrated on the same data. Appendix~\ref{app:char} characterises the aggregation step conditional on the geometry.

Section~\ref{sec:lit} relates the framework to the literature. Section~\ref{sec:geometry} develops the geometric construction and Section~\ref{sec:indices} the index and its properties: the two bounds, joint scale invariance, the transfer principle in welfare positions and its failure in money, and the threshold profile, with the aggregation step characterised in Appendix~\ref{app:char}. Section~\ref{sec:foundations} builds the foundations of the welfare scale: the necessity of tail compression, the parsimony of the stereographic compression, its behavioural precedent, the evidence on what a large negative value measures, and the role of zero. Section~\ref{sec:inference} develops inference, Section~\ref{sec:comparison} compares the framework with the standard measures, with transform-based practice and with the zonoid approach, Section~\ref{sec:empirical} reports the LIS and LWS illustration and the United States application, and Section~\ref{sec:conclusion} concludes.

\section{Related Literature}\label{sec:lit}

The framework belongs first to the axiomatic tradition of inequality measurement: Atkinson \citeyearpar{atkinson_1970} introduced the inequality-aversion parameter $\epsilon$ and the welfare-based ranking it induces, Sen \citeyearpar{sen_1973} established the axiomatic foundations of the Gini and related measures, Cowell and Kuga \citeyearpar{cowell_kuga_1981} derived a family of indices from axioms on a notion of \emph{distance} between individuals' income positions, and Shorrocks \citeyearpar{shorrocks_1980} characterised the decomposable measures. Cowell and Kuga's paper is the closest methodological antecedent. Their construction also begins from a pairwise distance, but theirs is directed and calibrated against the distribution's own mean, where the distance used here is a symmetric Riemannian metric calibrated against an external threshold. The sharper difference is one they identify themselves: the Gini coefficient cannot be written in their pairwise form at all, because for the Gini the distance between two individuals ``depends on the entire vector $y$'' rather than on the pair alone. The circular Gini can: the contribution of a pair is the arc distance between their two welfare positions, a function of the two incomes and $z$ and of nothing else, so raising a third individual's income leaves it untouched, whereas the same pair's normalised contribution to the standard Gini falls as the mean rises.

A second strand concerns whether the location of a gap should matter at all. Kolm's \citeyearpar{kolm_1976b} principle of diminishing transfers requires a given transfer to matter more the lower it takes place; \citet{shorrocks_foster_1987} formalise transfer sensitivity through composite transfers and show that the Gini does not satisfy it, because the Gini is a linear rank-weighted statistic \citep{mehran_1976} whose weights depend on rank and not on income level. The single-parameter Ginis of \citet{donaldson_weymark_1980} and \citet{yitzhaki_1983} tilt the rank weights toward the bottom or the top but remain functions of rank; \citet{aaberge_2009} places the Gini at the neutral point between downside and upside inequality aversion in a nested family of dominance criteria, and \citet{lambert_lanza_2006} identify the benchmark income above which raising an income increases the Gini. The circular Gini keeps the Gini's linear rank weights but reads each gap on a threshold-calibrated scale, so that location enters through the scale. The companion note \citep{ceriani_note} makes the comparison exact: the Gini is invariant to every equal-span composite transfer, and for composite transfers that straddle the median the circular Gini takes the transfer-sensitive side on non-negative incomes at every threshold. Two features distinguish this from the transfer-sensitive families. The location of sensitivity is fixed by an institutional standard, and the sensitivity is defined, and reverses direction, on the negative half-line, where the Atkinson indices, the mean logarithmic deviation and the Theil index are undefined.

Because the framework gives up invariance to equiproportionate income changes taken alone, it also joins a debate the literature has conducted for some time. Relative measures are invariant to equiproportionate changes in all incomes, absolute measures to equal additions, and the intermediate class of Bossert and Pfingsten \citeyearpar{bossert_pfingsten_1990} interpolates between the two. Atkinson and Brandolini \citeyearpar{atkinson_brandolini_2015}, returning to Dalton, argue that the choice among these invariance concepts is an ethical judgement rather than a technical one, and \citet{zheng_2007} proposes unit consistency, the requirement that rankings survive a change in the unit of measurement, as the minimal condition any measure should meet. The circular Gini is not a member of the intermediate class: its invariance is joint in $(y,z)$ (Proposition~\ref{prop:scale_invariance}), so scaling all incomes by $\lambda$ leaves the index unchanged only if the institutional threshold scales with them, and at a fixed threshold such a change moves the index in either direction depending on where the distribution sits relative to $z$. It is unit-consistent in Zheng's sense, and indeed unit-invariant, as soon as the threshold is expressed in the same units as income. It shares that literature's premise that the invariance a measure obeys is a substantive commitment; here the commitment is expressed by naming the institutional standard against which incomes are read.

The step onto the full real line is what lets the framework confront negative incomes and net worth. Once negative incomes are admitted the Gini can exceed unity and the mean in its normalisation can be small or negative \citep{chen_tsaur_rhai_1982,berrebi_silber_1985}, while generalised-entropy and Atkinson formulations impose positivity, so practitioners truncate at zero, substitute a small positive value, or analyse the positive sub-population separately; Hlasny, Ceriani, and Verme \citeyearpar{hlasny_ceriani_verme_2022} document on 57 harmonised datasets that the measured level, and at times the ordering, of poverty and inequality depends materially on which rule is applied. Two repair strategies exist. One renormalises the Gini so that the $[0,1]$ range is restored in the presence of negative attributes \citep{raffinetti_2015,raffinetti_2017,de_battisti_2019}, or argues for reporting the unadjusted coefficient even where it exceeds one \citep{lee_suh_2025}; the object measured is still the dispersion of incomes, and the fix, where there is one, is in the denominator. The other transforms the data before measuring it, with the inverse hyperbolic sine \citep{burbidge_magee_robb_1988,pence_2006} or the log-like map of \citet{ravallion_2017}; the introduction stated the two drawbacks, unboundedness and dependence on the currency unit, and Section~\ref{sec:comparison} quantifies them. The construction below differs on both counts: its scale is bounded, so no mean of transformed values appears in the normalisation, and its unit is the institutional threshold, chosen by the analyst instead of inherited from the currency.

The threshold itself has antecedents. Reference-income social welfare functions in the tradition of Zank \citeyearpar{zank_2007} privilege an externally chosen income level normatively and organise sensitivity around it; Shorrocks' \citeyearpar{shorrocks_1995} reformulation of the Sen index reads poverty gaps as shares of the line; and the prosperity gap of \citet{kraay_et_al_2023} averages the ratio of a threshold to income (Section~\ref{sec:comparison}). Here the threshold is the unit of a bounded welfare scale whose origin remains zero, and it is neither a poverty line to be reached nor a level to be subtracted (Section~\ref{sec:foundations}). Finally, the framework joins a small body of explicitly geometric approaches to inequality. The most developed is the lift-zonoid framework of \citet{koshevoy_mosler_1996} and \citet{mosler_2002}, which builds a convex body from the distribution and reads inequality from its volume and set-inclusion relations; the two programmes rest on different primitives, a convex body in one case and a Riemannian metric on the achievement space in the other, and Section~\ref{sec:comparison} compares them. Closer in form is the Vinci index of \citet{schlemmer_2022}, which weights each pair's Gini contribution by the angle between the two incomes viewed from the origin and thereby obtains transfer sensitivity; it uses no threshold, its angle is a property of the pair and not of a scale applied to each income, and it admits negative values only while fewer than half of the observations are non-positive. The present construction applies a single threshold-calibrated map to each income, and the calibration is carried by the geometry.

\section{The Geometric Construction}\label{sec:geometry}

This section fixes the welfare space and the distance on it: the unit circle and arc length along it. The rest of the section says how incomes are placed on the circle and why the resulting distance reads as a welfare distance.

Let $\mathcal{Y} = \mathbb{R}$ denote the admissible income space, where income stands throughout for whatever signed resource is being measured, net worth included, and let $z > 0$ denote a positive welfare threshold or calibration benchmark, a poverty line or another institutionally meaningful resource level. Normalise income by the threshold, $u = y/z$, and represent the normalised income line as the tangent to a circle $\mathcal{C}$ at the point where $u = 0$, with $u$ measured along that tangent in units of the diameter, so that the point of the tangent line with coordinate $u$ is $(2u,-1)$ and the ray from the North pole through it meets the circle at the angle $\theta = 2\arctan u$ defined below. Taking $\mathcal{C}$ to be the unit circle centred at the origin, the point of tangency is the South pole and the four cardinal points are
\[
S = (0, -1), \quad E = (1, 0), \quad N = (0, 1), \quad W = (-1, 0).
\]
Parameterise the points of $\mathcal{C}$ by the angle $\theta$ subtended at the centre between the radius through the South pole and the radius through the point, signed positive towards $E$: thus $\theta = 0$ at $S$, $\theta = \pi/2$ at $E$, and $\theta = -\pi/2$ at $W$. The North pole is the one point reached from both directions, at $+\pi$ eastward and $-\pi$ westward; it is removed from the welfare space below, leaving $\theta \in (-\pi,\pi)$. Stereographic projection from the North pole $N$ is the standard half-angle map relating normalised income and angle,
\begin{equation}\label{eq:projection}
u(\theta) \;=\; \tan(\theta/2), \qquad \theta \in (-\pi, \pi),
\end{equation}
with the inverse
\begin{equation}\label{eq:inverse_projection}
\theta(u) \;=\; 2 \arctan(u) = 2 \arctan(y/z), \qquad u \in \mathbb{R},
\end{equation}
so that an income $y$ occupies the welfare position $2\arctan(y/z)$.
The projection is a bijection between $\mathcal{Y} = \mathbb{R}$ and $\mathcal{C} \setminus \{N\}$: $u=0$ ($y=0$) maps to $S$, $u=1$ ($y=z$) to $E$, $u=-1$ ($y=-z$) to $W$, and the North pole is the common limit point of $y \to +\infty$ (from the East side, $\theta \to +\pi$) and $y \to -\infty$ (from the West side, $\theta \to -\pi$).

\begin{remark}\label{rem:radius_z}
The calibration is carried entirely by the normalisation $u = y/z$. Under it, (i) the threshold $y = z$ maps to a cardinal point of the circle ($u=1$, the East point $E$); (ii) the arc from $S$ ($y=0$) to $E$ ($y=z$) has the same length as the arc from $E$ to $N$ ($y \to \infty$), so the threshold partitions the positive-income arc into equal halves; and (iii) the construction depends on income only through the dimensionless ratio $u = y/z$, giving the framework joint scale invariance in $(y, z)$. Normalising by the threshold is by itself inert: any measure that is scale-invariant in income is unchanged by it. What gives $z$ purchase is that the normalised income is then passed through the nonlinear map $\theta = 2\arctan(u)$, whose sensitivity depends on where $u$ sits relative to $1$. These are properties of the calibration; the circle's radius is immaterial, since it cancels in every normalised index below.
\end{remark}

\begin{figure}[!htbp]
\centering
\resizebox{\textwidth}{!}{%
\begin{tikzpicture}[>=Latex]
\pgfmathsetmacro{\R}{2.2}
\pgfmathsetmacro{\up}{0.5}
\pgfmathsetmacro{\ur}{2.0}
\pgfmathsetmacro{\un}{-0.7}
\pgfmathsetmacro{\ud}{-2.0}
\coordinate (O) at (0,0);
\coordinate (N) at (0,\R);
\coordinate (S) at (0,-\R);
\coordinate (E) at (\R,0);
\coordinate (W) at (-\R,0);
\draw[thick] (-4.6*\R,-\R) -- (4.8*\R,-\R) node[right] {$u=y/z$};
\draw[thick] (O) circle (\R);
\foreach \uu/\cpos/\nm in {\ud/{above left}/1, \un/{below left}/2, \up/{below right}/3, \ur/{above right}/4}{
 \pgfmathsetmacro{\th}{2*atan(\uu)}
 \pgfmathsetmacro{\cx}{\R*sin(\th)}
 \pgfmathsetmacro{\cy}{-\R*cos(\th)}
 \draw[dashed] (N) -- (2*\R*\uu,-\R);
 \fill (\cx,\cy) circle (1.4pt) node[\cpos,font=\small,inner sep=1.5pt] {$P(u_{\nm})$};
 \fill (2*\R*\uu,-\R) circle (1.4pt) node[below,font=\small,inner sep=2.5pt] {$u_{\nm}$};
}
\foreach \uu/\lbl in {1/{$u=1$}, -1/{$u=-1$}}{
 \draw[dashed] (N) -- (2*\R*\uu,-\R);
 \fill (2*\R*\uu,-\R) circle (1.4pt) node[below,font=\small,inner sep=2.5pt] {\lbl};
}
\fill (N) circle (1.4pt) node[above] {$N:\ u=\pm\infty$};
\fill (E) circle (1.4pt) node[right] {$E:\ u=1$};
\fill (W) circle (1.4pt) node[left] {$W:\ u=-1$};
\fill (S) circle (1.4pt) node[below=2pt] {$S:\ u=0$};
\fill (O) circle (1.0pt) node[above right] {$O$};
\draw[thin] (O) -- (E) node[midway,above] {$1$};
\end{tikzpicture}}
\caption{Stereographic projection of normalised income $u=y/z$ onto the unit circle from the North pole $N$. Zero income or net worth, $u=0$, maps to the South pole $S$, the threshold $u=1$ ($y=z$) to the East point $E$, $u=-1$ ($y=-z$) to the West point $W$, and $u\to\pm\infty$ to $N$. Positive achievements trace the right arc $S\!\to\!E\!\to\!N$, which the threshold, landing on the East point $E$, partitions into two pieces of equal length (Remark~\ref{rem:radius_z}). Negative achievements trace the mirror-image left arc $S\!\to\!W\!\to\!N$, and are admitted on equal terms with positive ones.}
\label{fig:circle_proj}
\end{figure}
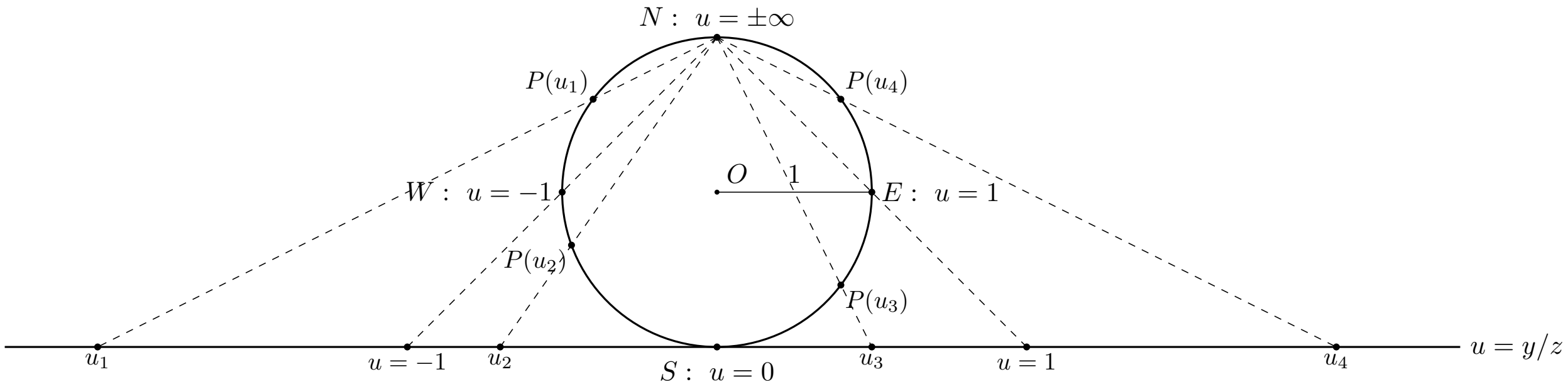

Figure~\ref{fig:circle_proj} illustrates the projection and its cardinal points. The resulting geometric representation is the \emph{welfare space}. It is the \emph{punctured circle}
\[
\mathcal{C}^{\circ} \;=\; \mathcal{C} \setminus \{N\},
\]
the circle with the North pole removed. The puncture follows from the projection: $N$ is the limiting image of $u \to \pm\infty$ and is attained by no real income, so it is not a point of the achievement space. Formally, $\mathcal{C}^{\circ}$ is a one-dimensional Riemannian manifold: the angular coordinate $\theta \in (-\pi,\pi)$ is a one-to-one global coordinate, the induced metric is the arc-length metric $ds = |d\theta|$, and the geodesic distance is simply arc length along the circle,
\begin{equation}\label{eq:circumferential_distance}
d(y, y') \;=\; |\theta(y) - \theta(y')| \;=\; \bigl|2\arctan(y/z) - 2\arctan(y'/z)\bigr|,
\qquad y, y' \in \mathbb{R}.
\end{equation}
This is the intrinsic geodesic distance on $\mathcal{C}^{\circ}$: the competing arc, the one through $N$, is not a path in the space at all, because it would have to pass through the missing point. Puncturing the circle is therefore what makes the arc avoiding $N$ the unique geodesic, and what makes the welfare ordering and the geometry agree by construction. The supremum of $d$, approached in the limit as $y \to -\infty$ and $y' \to +\infty$, is the full circumference
\begin{equation}\label{eq:max_distance}
d_{\sup} \;=\; 2\pi,
\end{equation}
approached but never attained, since $N$ is excluded and hence $|\theta_i|<\pi$ for every income.

The projection \eqref{eq:projection} admits a direct welfare interpretation. The map $\theta(y) = 2\arctan(y/z)$ is an arctan \emph{welfare scale} on normalised income (a measurement construct, not a claim about cardinal utility), strictly increasing and continuous on $\mathbb{R}$, with $\theta(0) = 0$ and $\theta(\pm\infty) = \pm\pi$. Its slope in normalised income is $d\theta/du = 2/(1+u^2)$, peaking at $u=0$; in income terms the sensitivity of the welfare position is
\begin{equation}\label{eq:marginal_utility}
\frac{d\theta}{dy} \;=\; \frac{2z}{z^2 + y^2},
\end{equation}
symmetric in $y$, peaking at $y = 0$ with value $2/z$, equal to $1/z$ at $y = \pm z$, and tending to zero as $|y| \to \infty$. This is a symmetric, single-peaked profile of diminishing sensitivity centred at $y = 0$: the welfare position responds most sharply to income at the origin $y = 0$, and extreme abundance and extreme deficit are both insensitive to marginal income changes. Circumferential distance is distance on this welfare scale. Whether this is the right profile, and in particular why sensitivity should fall away below zero as well as above it, is the subject of Section~\ref{sec:foundations}.

\section{The Inequality Index and its Properties}\label{sec:indices}

\begin{definition}[Circular Gini]\label{def:spherical_gini}
For an income distribution $y = (y_1, \ldots, y_n) \in \mathbb{R}^n$ and threshold $z > 0$, the \emph{circular Gini index} is
\begin{equation}\label{eq:spherical_gini}
G_S(y, z) \;=\; \frac{1}{\pi n^2} \sum_{i, j} d(y_i, y_j)
\;=\; \frac{1}{\pi n^2} \sum_{i, j} \bigl|\theta_i - \theta_j\bigr|,
\end{equation}
where $\theta_k = \theta(y_k) = 2\arctan(y_k/z)$ is the welfare position of individual $k$.
\end{definition}

The normalisation parallels the standard Gini coefficient in its mean-difference form, $G = \sum_{i,j}|y_i - y_j| / (2n^2 \bar{y})$, the representation relevant here among several equivalent ones: an average of pairwise distances divided by its supremum. Writing $\bar{d} = n^{-2}\sum_{i,j} d(y_i,y_j)$ for the average pairwise welfare distance, $G_S = \bar{d}/\pi$. The denominator is not the circumference: a single pair can approach a separation of $2\pi$, but at most half of the ordered pairs in a population can be cross-pole pairs, so the population average is bounded by $\pi$, and Proposition~\ref{prop:boundedness} shows that bound is approached by an equal split between the two extremes. Like the Gini's own benchmark it is exact only in the limit: for fixed odd $n$ the bound is $\pi(1-1/n^2)$, just as the monetary mean difference reaches only $2\bar y(n-1)/n$ when one individual holds everything. The difference is that $\pi$ carries no moment of the data, so no mean appears in the denominator and the index is well defined for any sign pattern of incomes, including distributions with $\bar{y} \leq 0$. Equivalently, $G_S$ is the normalised Gini mean difference of the transformed positions $\theta(y)$: because $\mathcal{C}^{\circ}$ with its intrinsic metric is isometric to $(-\pi,\pi)$ in the $\theta$-coordinate, the two descriptions coincide. The geometric construction motivates the particular bounded transformation, its calibration to $z$, and the normalisation; it introduces no degree of freedom beyond the welfare metric itself.

\begin{definition}[Circular inequality class]\label{def:spherical_class}
For $\alpha \geq 1$, the \emph{circular inequality class with severity parameter $\alpha$} is
\begin{equation}\label{eq:spherical_class}
I_\alpha(y, z) \;=\; \frac{2}{n^2} \sum_{i, j} \left(\frac{d(y_i, y_j)}{2\pi}\right)^{\!\alpha}.
\end{equation}
At $\alpha = 1$, $I_1 = G_S$. At $\alpha > 1$, $I_\alpha$ places greater relative weight on large pairwise welfare distances by downweighting smaller ones more strongly, and acts as a severity measure. Remark~\ref{rem:alpha_range} shows that the normalisation fails outside this range.
\end{definition}

\begin{proposition}[Boundedness]\label{prop:boundedness}
For all $\alpha \geq 1$, $I_\alpha(y, z) \in [0, 1)$, with $I_\alpha = 0$ if and only if $y_1 = \dots = y_n$. The bound $1$ is sharp for even $n$ (approached, but not attained, as half the population tends to $-\infty$ and half to $+\infty$) and asymptotically sharp as $n\to\infty$; for fixed odd $n$ the supremum is $1-1/n^2$.\footnote{An exact $[0,1]$ range at every sample size could be restored by dividing by the $n$-specific supremum $4\lfloor n/2\rfloor\lceil n/2\rceil/n^2$, in the spirit of the familiar small-sample correction to the Gini coefficient. The correction is not applied here: the factor depends on the parity of $n$, and therefore violates replication invariance (axiom B2 of Appendix~\ref{app:char}): replicating an odd-sized population an even number of times would move the corrected index while leaving the distribution it describes untouched. The shortfall it would remove is $1/n^2$, which lies below reporting precision at any survey sample size.}
\end{proposition}

\begin{proof}
Non-negativity and the characterisation of $I_\alpha = 0$ are immediate. Since $\theta_i \in (-\pi,\pi)$, every normalised pairwise distance satisfies $\delta_{ij} := d(y_i,y_j)/(2\pi) = |\theta_i - \theta_j|/(2\pi) \in [0,1)$. For $\alpha \geq 1$ it follows that $\delta_{ij}^{\alpha} \leq \delta_{ij}$ pointwise, whence
\[
I_\alpha \;=\; \frac{2}{n^2}\sum_{i,j} \delta_{ij}^{\alpha} \;\leq\; \frac{2}{n^2}\sum_{i,j} \delta_{ij} \;=\; G_S,
\]
so it suffices to bound $G_S$. Order the welfare positions and apply the standard rearrangement identity (used again in the proof of Proposition~\ref{prop:pigou_dalton}),
\[
\sum_{i,j}|\theta_i-\theta_j| \;=\; 2\sum_{r=1}^{n}(2r-n-1)\,\theta_{(r)} .
\]
The right-hand side is a linear functional of the ordered positions with rank weights $2r-n-1$, negative below the median rank and positive above it. Its supremum over the open cube $(-\pi,\pi)^n$ is therefore attained in the limit by sending $\theta_{(r)} \to -\pi$ wherever the weight is negative and $\theta_{(r)} \to +\pi$ wherever it is positive, a configuration that is automatically ordered, and equals $2\pi\sum_{r}|2r-n-1|$. Since $\sum_{r}|2r-n-1|$ equals $n^2/2$ for even $n$ and $(n^2-1)/2$ for odd $n$, this gives
\[
G_S \;=\; \frac{1}{\pi n^2}\sum_{i,j}|\theta_i-\theta_j| \;<\;
\begin{cases}
1, & n \text{ even},\\[2pt]
1 - 1/n^2, & n \text{ odd},
\end{cases}
\]
the inequality strict because $|\theta_i| < \pi$ for every $i$. The same configuration is the polarised limit in which $k = \lfloor n/2 \rfloor$ individuals tend to $-\infty$ and the rest to $+\infty$; there the cross-group normalised distances tend to $1$, so $I_\alpha \to 4k(n-k)/n^2$ for every $\alpha \geq 1$, which equals $1$ for even $n$ and $1-1/n^2$ for odd $n$. The bounds are thus sharp.
\end{proof}

\begin{proposition}[Sign-specific bound]\label{prop:signbound}
If all incomes are non-negative, or all are non-positive, then $G_S(y,z) < \tfrac12$ for even $n$ and $G_S(y,z) < \tfrac12(1-1/n^2)$ for odd $n$, and the bounds are sharp: they are approached as half the population tends to $0$ and half to $+\infty$ (or $-\infty$). Consequently $G_S(y,z) \geq \tfrac12$ requires incomes of both signs.
\end{proposition}

\begin{proof}
With all incomes non-negative, $\theta_i \in [0,\pi)$, so in the rearrangement identity of the previous proof the supremum of $2\sum_r (2r-n-1)\theta_{(r)}$ over $[0,\pi)^n$ is attained in the limit by sending $\theta_{(r)}\to 0$ where the weight is negative and $\theta_{(r)}\to\pi$ where it is positive, which gives $2\pi\sum_r \max(2r-n-1,0) = \pi n^2/2$ for even $n$ and $\pi(n^2-1)/2$ for odd $n$; dividing by $\pi n^2$ gives the bounds, strict because $\theta_i<\pi$. The limiting configuration is half the population at the South pole and half approaching the North pole from the East. The non-positive case is the mirror image.
\end{proof}

For a distribution of a single sign the relevant ceiling is one half, not one: a circular Gini of $0.31$ on a positive-income distribution stands at more than sixty per cent of what such a distribution can attain, and the values of Section~\ref{sec:empirical} should be read against that ceiling. Conversely a value at or above one half is a signature: it cannot be produced by dispersion among incomes of one sign, however extreme, and certifies polarisation across zero, with mass far into deficit facing mass far into abundance. The global range $[0,1)$ is reached only through the South pole.

\begin{remark}[Why $\alpha \geq 1$]\label{rem:alpha_range}
The restriction is necessary. For $0 < \alpha < 1$ the map $t \mapsto t^{\alpha}$ is strictly concave on $[0,1]$, so it inflates intermediate pairwise distances relative to extreme ones and the normalisation no longer bounds the index by one. Place $a$ individuals at $y \to -\infty$, $b$ at $y = 0$ and $a$ at $y \to +\infty$: the normalised distances are $1$ between the two extreme groups and $\tfrac12$ between each of them and the centre, so with $c = 2^{-\alpha}$ and $t = b/a$,
\[
I_\alpha \;\longrightarrow\; \frac{4 + 8ct}{(2+t)^2},
\qquad
\max_{t \geq 0} I_\alpha \;=\; \frac{4c^2}{4c-1} \;=\; 1 + \frac{(2c-1)^2}{4c-1} \;>\; 1
\]
for every $\alpha \in (0,1)$, the maximum occurring at the interior point $t^{*} = 2-2^{\alpha}$. At $\alpha = \tfrac12$ the supremum is $1.094$. At $\alpha = 1$ the optimum moves to the boundary $t^{*} = 0$, the two-point split of the proposition, and the value falls back to exactly one. Sub-unit severity parameters are therefore excluded, as the transfer principle of Proposition~\ref{prop:pigou_dalton} independently requires; non-positive $\alpha$ is inadmissible because zero pairwise distances make $t^{\alpha}$ undefined at $\alpha < 0$ and degenerate at $\alpha = 0$.
\end{remark}

\begin{proposition}[Joint scale invariance]\label{prop:scale_invariance}
For all $\lambda > 0$, $G_S(\lambda y, \lambda z) = G_S(y, z)$ and $I_\alpha(\lambda y, \lambda z) = I_\alpha(y, z)$ for all $\alpha$.
\end{proposition}

\begin{proof}
Immediate, since \eqref{eq:spherical_gini} and \eqref{eq:spherical_class} depend on incomes only through the ratios $y_i/z$.
\end{proof}

\begin{proposition}[Transfer principle in welfare positions]\label{prop:pigou_dalton}
$G_S$, and for $\alpha \geq 1$ the class $I_\alpha$, are Schur-convex in the welfare positions $(\theta_1,\dots,\theta_n)$: a rank-preserving, mean-preserving spread of two welfare positions, moving them apart by equal and opposite amounts, strictly increases the index, and the reverse equalising transfer strictly decreases it.
\end{proposition}

\begin{proof}
Sort the welfare positions increasingly, $\theta_{(1)} \leq \dots \leq \theta_{(n)}$. A standard rearrangement gives
\[
\sum_{i,j} |\theta_i - \theta_j| \;=\; 2 \sum_{r=1}^{n} (2r - n - 1)\, \theta_{(r)},
\]
a positive multiple of the Gini mean difference of $\theta$, whose partial derivative in $\theta_{(r)}$ is proportional to the rank weight $2r - n - 1$, nondecreasing in rank; by Schur's criterion $G_S$ is Schur-convex in $\theta$. For $I_\alpha$ with $\alpha \geq 1$, each term $|\theta_i - \theta_j|^\alpha$ is convex in the pair, so $\sum_{i,j} |\theta_i - \theta_j|^\alpha$ is symmetric and convex, hence Schur-convex, in $\theta$. An equalising (gap-narrowing) transfer in $\theta$ therefore weakly decreases the index, and a disequalising (gap-widening) transfer strictly increases it. Strictness is explicit for $G_S$: moving the positions of ranks $r<s$ apart by $\delta>0$, with both remaining in $(-\pi,\pi)$ and the ordering preserved, changes $\sum_{i,j}|\theta_i-\theta_j|$ by exactly $4\delta(s-r)>0$. For $\alpha>1$ strictness follows from strict convexity of $t\mapsto t^{\alpha}$ on the positive distances affected.
\end{proof}

\begin{proposition}[Monetary transfers]\label{prop:monetary}
Let $y'$ be obtained from $y$ by a rank-preserving progressive monetary transfer of $\delta>0$ from the individual of rank $s$ to the individual of rank $r<s$, so that $y'$ is majorised by $y$ at the same mean (and Lorenz-dominates it when the mean is positive).
\begin{enumerate}
 \item[(i)] If $2r \le n+1 \le 2s$, so that the recipient is at or below the median rank and the donor at or above it, then $G_S(y',z) \le G_S(y,z)$ for every $z>0$ and every sign pattern of incomes.
 \item[(ii)] If both individuals lie on the same side of the median rank, the transfer can raise the index. For a small transfer between non-negative incomes $y_{(r)}<y_{(s)}$ on the upper side, $G_S$ rises if and only if
 \[
 (2r-n-1)\,\theta'(y_{(r)}) \;>\; (2s-n-1)\,\theta'(y_{(s)}), \qquad \theta'(y)=\frac{2z}{z^2+y^2}.
 \]
\end{enumerate}
In particular $G_S$ is not Lorenz-consistent in income space: at $z=1$, moving $0.5$ from the individual at $12.5$ to the individual at $2.5$ in $(0,\,1,\,2.5,\,12.5)$ is progressive and rank-preserving, yet raises $G_S$ from $0.388$ to $0.392$.
\end{proposition}

\begin{proof}
Differentiating the rank-weight form of \eqref{eq:spherical_gini} along the transfer, with $w_r=2r-n-1$, gives $\tfrac{\pi n^2}{2}\,dG_S/d\delta = w_r\theta'(y_{(r)}) - w_s\theta'(y_{(s)})$, the recipient's position rising and the donor's falling, and rank preservation keeps the weights attached to the same individuals along the path. In case (i) $w_r\le 0\le w_s$ and $\theta'>0$, so the derivative is non-positive throughout and the claim follows by integration. In case (ii) both weights have the same sign and the derivative has the sign of the displayed difference; the example is a direct computation.
\end{proof}

Transfers that cross the median behave as the Pigou--Dalton principle demands, whatever the signs of the incomes and whatever the threshold; transfers confined to one half of the ranking can go either way, because $\theta$ is strictly increasing but nonlinear, convex for $y<0$ and concave for $y>0$, so a fixed monetary amount taken from a donor in the flat region of the scale narrows the welfare gap by less than the same amount widens it for a recipient in the steep region. Monetary and welfare-position transfers coincide only where $\theta$ is locally linear. Locating the principle in welfare positions is the content of the construction. The precedent is the variance of logarithms, a widely used dispersion measure that is Pigou--Dalton consistent in logarithmic rather than income units and can itself fall under a regressive transfer among high incomes \citep{foster_ok_1999}; transform-based measures generically lose transfer consistency in income, and here the transform delivers boundedness on the signed line and the calibration to $z$.

\begin{remark}[Fixed and estimated thresholds]\label{rem:endogenous_z}
Proposition~\ref{prop:monetary} holds at a fixed $z$. When the threshold is itself a statistic of the distribution, as under the relative convention of Section~\ref{sec:empirical}, where $z$ is a fraction of the median, a transfer can move the threshold, and the composite map $y \mapsto G_S\bigl(y, 0.6\,\mathrm{med}^{+}(y)\bigr)$, with $\mathrm{med}^{+}$ the median of positive incomes as in Section~\ref{sec:empirical} (here the median itself), does not inherit part (i). The strictly positive profile $(1,2,3,4,200)$ and its image $(1,2,3.1,4,199.9)$ under a progressive transfer from the richest individual to the median one satisfy the rank condition of (i): at $z=1.8$ the index falls, from $0.246434$ to $0.246433$, as (i) requires, but the transfer raises the median from $3$ to $3.1$ and the relative threshold from $1.8$ to $1.86$, and the index computed at the recomputed threshold rises from $0.2464$ to $0.2496$. The guarantee of (i) is a property of the index at a given calibration; an estimated calibration defines a different functional, whose transfer behaviour combines that of the index with that of the statistic fixing $z$. Institutional thresholds, which the construction is designed for, are fixed by definition.
\end{remark}

\begin{remark}[Location of gaps]\label{rem:location}
The same nonlinearity makes the index sensitive to where a gap sits. Fix ranks $r<r+k\le s<s+k$, take an amount $\delta$ from the individual at rank $r$ and give it to the individual at rank $r+k$, and take the same amount from the individual at rank $s+k$ and give it to the individual at rank $s$, preserving the ordering: a regressive transfer offset by a progressive transfer of equal size and equal rank span. Because the Gini's rank weights $2r-n-1$ are linear, the two changes cancel exactly and the Gini coefficient is unchanged, wherever in the distribution the transfers occur; this is the precise form of its failure of transfer sensitivity \citep{shorrocks_foster_1987}. The circular Gini keeps the same rank weights but reads each income on the scale $\theta$, whose sensitivity $2z/(z^2+y^2)$ is strictly decreasing on the positive half-line for every $z$. The companion note \citep{ceriani_note} proves that on non-negative incomes $G_S$ strictly increases under every such transfer, at every threshold, whenever the regressive transfer starts at or below the median rank and the progressive one ends at or above it, and illustrates the result with two four-person profiles that share a mean, a Gini coefficient, a variance and every pairwise gap. On the negative half-line the sensitivity is increasing and the direction reverses, which is the metric counterpart of the informational argument of Section~\ref{sec:foundations}; on signed data the direction can depend on $z$, and the threshold profile $z \mapsto G_S(y,z)$ discussed after Proposition~\ref{prop:threshold_sensitivity} is then the object to report.
\end{remark}

\begin{proposition}[Threshold sensitivity]\label{prop:threshold_sensitivity}
For a fixed non-degenerate distribution $y$, $G_S(y, z) \to 0$ as $z \to \infty$, at rate $z^{-1}$: writing $\Delta = n^{-2}\sum_{i,j}|y_i-y_j|$ for the Gini mean difference,
\[
z\,G_S(y,z) \;\longrightarrow\; \frac{2\Delta}{\pi}.
\]
As $z \to 0^+$,
\[
G_S(y, z) \;\longrightarrow\; \frac{1}{n^2}\sum_{i,j}\bigl|\,\mathrm{sgn}(y_i)-\mathrm{sgn}(y_j)\,\bigr|,
\]
which vanishes if and only if all $\mathrm{sgn}(y_i)$ take the same value (all incomes strictly positive, all strictly negative, or all exactly zero) and is strictly positive otherwise. When all incomes are strictly positive (or all strictly negative), $G_S(y, \cdot)$ vanishes at both ends and attains an interior maximum.
\end{proposition}

\begin{proof}
As $z \to \infty$, $\theta(y) = 2y/z + O(z^{-3})$ uniformly on the finite set $\{y_1,\dots,y_n\}$, so every $\theta_i \to 0$, all pairwise distances vanish, and $|\theta_i-\theta_j| = 2|y_i-y_j|/z + O(z^{-3})$; multiplying \eqref{eq:spherical_gini} by $z$ gives $z\,G_S \to (\pi n^2)^{-1}\sum_{i,j}2|y_i-y_j| = 2\Delta/\pi$. As $z \to 0^+$, $\theta_i \to \pi\,\mathrm{sgn}(y_i)$, whence $|\theta_i-\theta_j| \to \pi|\mathrm{sgn}(y_i)-\mathrm{sgn}(y_j)|$ and $G_S$ tends to the stated limit, which vanishes iff all $\mathrm{sgn}(y_i)$ coincide. When all incomes share a strict sign the limit is $0$ at both ends, and continuity of $G_S$ in $z$ on $(0,\infty)$ with positivity at intermediate $z$ gives an interior maximum.
\end{proof}

The coarse end locates the framework in the debate of Section~\ref{sec:lit}. Since $\Delta/2$ is the \emph{absolute} Gini, the mean difference itself with no division by the mean, the index is asymptotically proportional to an absolute inequality measure as the threshold grows, with a data-free constant, and unlike the relative Gini this limit survives $\bar y \leq 0$. The threshold therefore interpolates: relative-like behaviour when $z$ tracks the distribution's own scale, absolute-like behaviour when it is coarse relative to it.

Proposition~\ref{prop:threshold_sensitivity} is also the reason the threshold is best reported as a profile rather than a point. Because $G_S(y,\cdot)$ is continuous in $z$ and vanishes at both ends for a distribution of one strict sign, no single value of $z$ can be read as \emph{the} inequality of $y$; what the framework delivers is the whole curve $z \mapsto G_S(y,z)$, an \emph{inequality lens} whose height and position are themselves the object of interest. Two distributions may cross along it, one being the more unequal when read against a subsistence line and the less unequal when read against a median-income standard, and where they cross is an economically interpretable quantity. A reader who rejects the analyst's choice of $z$ can take the value at their own. Section~\ref{sec:empirical} estimates such profiles on microdata (Figure~\ref{fig:profiles}) and finds the peak at a threshold of the same order as typical resources; Section~\ref{sec:comparison} returns to the welfare-theoretic reading.

\paragraph{The aggregation step.} Conditional on the circular geometry, the class $I_\alpha$ is the only family of indices that aggregates additively over pairs, depends on a pair only through its geodesic distance, is homogeneous in that distance and takes the value one in the polarised limit (Appendix~\ref{app:char}). The result fixes how welfare distances are added up once the circle has been chosen, and leaves a single degree of freedom, the severity parameter $\alpha$; it does not derive the circle, which is the substantive commitment and is defended on other grounds in the next section.

\section{Foundations of the Welfare Scale: Boundedness, Behaviour, and Evidence}\label{sec:foundations}

The characterisation of Appendix~\ref{app:char} is conditional on the geometry, and the geometry implies a specific sensitivity profile. Recall \eqref{eq:marginal_utility}: the sensitivity of the welfare position to income, $d\theta/dy = 2z/(z^2+y^2)$, is maximal at $y=0$ and declines symmetrically with $|y|$. On the positive half-line, declining sensitivity has the same curvature as diminishing marginal utility, the standard assumption of normative economics from Bernoulli through Atkinson \citeyearpar{atkinson_1970}, and so has a familiar normative counterpart. On the negative half-line, the scale asserts something the classical tradition does not: equal monetary differences at extreme negative values translate into progressively smaller welfare-position distances than the same differences near zero. A welfarist extrapolating marginal-utility logic below zero would expect the opposite.

The scale makes two claims of different standing. The first is that the index measures dispersion on a stipulated scale that is monotone in resources: the ordering of positions is the ordering of incomes on the whole real line, so a household with a large measured loss sits below one with nothing, and nearly as far from a very rich household as the scale allows. That claim holds by construction, and it is a commitment, since the evidence reviewed below says that the magnitude of a loss is a poor guide to material welfare and says nothing about where a loss should be placed relative to zero. The second claim is that distances on the scale track differences in material welfare. The grounds below support it unevenly: well on the positive half-line, where the scale has the curvature of diminishing marginal utility, and less well on the negative half-line, where the informational argument justifies compressing distances but not the ordering itself. The term welfare position is used in the first sense throughout.

\subsection*{The necessity of tail compression}

Some attenuation at the extremes is entailed by boundedness itself.

\begin{proposition}[Bounded scales compress both tails]\label{prop:compression}
Let $f\colon \mathbb{R} \to \mathbb{R}$ be strictly increasing with bounded range. Then for every $c > 0$ the set $\{y : f'(y) \geq c\}$ has finite Lebesgue measure (where $f'$ exists almost everywhere by monotonicity). In particular, there is no strictly increasing bounded transformation of the real line whose marginal sensitivity remains bounded away from zero on either tail: if one requires $f'(y) \geq c > 0$ for all $y$ below (or above) some level, then $f(y) \to -\infty$ (respectively $+\infty$) and boundedness fails.
\end{proposition}

\begin{proof}
A monotone function is differentiable almost everywhere. For any $a < b$ the integral $\int_a^b f'(y)\,dy$ is at most $f(b) - f(a)$, which is at most $\sup f - \inf f < \infty$. If $f' \geq c$ on a set $S$ of infinite measure, then $\int_S f' \geq c\,|S|$ is infinite, a contradiction. The tail statement follows by taking $S$ to be a tail interval.
\end{proof}

Tail compression is therefore not specific to the present construction: every bounded, order-preserving welfare scale on the whole real line attenuates sensitivity in both tails, and the property follows from admitting arbitrary negative values while retaining boundedness. Proposition~\ref{prop:compression} says only that marginal sensitivity cannot remain bounded away from zero over a tail; it does not dictate the smooth profile that the arctangent supplies. The choices specific to the present construction are where the compression is centred, how fast it sets in, and how the two tails are treated relative to one another.

Stereographic projection makes these choices parsimoniously. The profile has a single calibration parameter, the externally supplied scale $z$; it is symmetric around the natural origin of the signed income variable; its half-sensitivity points fall exactly at $|y| = z$, giving the threshold an intrinsic meaning on the welfare scale; and its tails decay polynomially rather than exponentially, so compression sets in gradually. The last two properties do not characterise the arctangent; they distinguish it from the standard alternatives and give the threshold a transparent reading on the welfare scale.\footnote{Write the scale as $\theta = f(y/z)$ with $f$ bounded, increasing and odd. The arctangent has $f'(u) = 2/(1+u^2)$, so $f'(1)/f'(0) = \tfrac12$ exactly: the threshold is the income at which the scale's discriminating power has halved. At their conventional parameterisations the usual alternatives do not ($\tanh u$ gives $0.420$, $u/\sqrt{1+u^2}$ gives $0.354$, $\mathrm{erf}(u)$ gives $0.368$), and they differ in the tail, where arctangent sensitivity decays polynomially, $f'(u) \sim 2/u^2$, against exponentially for $\tanh$: at $u = 10$ the sensitivities relative to the peak are $9.9\times10^{-3}$ and $8.2\times10^{-9}$. With heavy-tailed wealth data, exponential compression amounts to truncation. Two limits apply. The half-sensitivity point is partly a matter of parameterisation: $\tanh(cu)$ with $c = \log(1+\sqrt2)$ attains it exactly, though its tail stays exponential. And the two properties together do not isolate the arctangent, since $f_p'(u) = (1+|u|^p)^{-1}$ integrates to a bounded increasing odd map with $f_p'(1)/f_p'(0) = \tfrac12$ and polynomial tails for every $p>1$, the arctangent being $p=2$. What selects $p=2$ is the geometry, since it is the scale stereographic projection induces, and the circle is the substantive modelling commitment (Appendix~\ref{app:char}).} The half-sensitivity reading is concrete: below the threshold every marginal euro moves the welfare position by more than half the maximal amount, above it by less, so the institutional line marks the half-sensitivity point of the scale. Among the transformations that Proposition~\ref{prop:compression} forces to compress somewhere, this is a parsimonious one-parameter way to do it. Whether the choice among them matters for what the index says is an empirical question, and Section~\ref{sec:empirical} answers it on United States, LIS and LWS data by recomputing the index under four alternative bounded odd scales calibrated to the same half-sensitivity point: levels differ, as they must, while rankings are highly similar and the profiles broadly alike in shape, and on wealth the scale matters less than the negative-value convention does for the standard Gini.

\subsection*{Diminishing sensitivity: the behavioural precedent}

Behavioural evidence provides an independent precedent for the curvature pattern that the boundedness argument leaves open. The arctan transform is S-shaped: concave for gains ($y>0$), convex for losses ($y<0$), steepest at the origin. The curve is thus centred on zero, not on $z$: the inflection sits at $y=0$ whatever the threshold, which fixes only the scale on which distance from the origin is read. The arctan scale has the concave-for-gains, convex-for-losses pattern associated with \emph{diminishing sensitivity} in prospect theory \citep{kahneman_tversky_1979,tversky_kahneman_1992}: people discriminate differences less sharply the further outcomes lie from the reference point, in both directions, a canonical illustration being that the difference between losing $1{,}000$ and losing $1{,}100$ is perceived as smaller than the difference between losing $0$ and losing $100$. The circular Gini can therefore be read as the Gini mean difference of incomes transformed by a prospect-theory-style diminishing-sensitivity function, joining the programme, initiated for poverty and welfare measurement by J\"antti, Kanbur, Nyyss\"ol\"a and Pirttil\"a \citeyearpar{jantti_kanbur_nyyssola_pirttila_2014} and grounded in the reference-dependence tradition of K\H{o}szegi and Rabin \citeyearpar{koszegi_rabin_2006}, of building behavioural regularities into distributional measurement. One element of the full prospect-theoretic apparatus is deliberately absent: \emph{loss aversion}, the kink at the reference point that makes the loss side steeper by a factor $\lambda>1$. The transform here is smooth ($\lambda = 1$); the loss-averse generalisation, which has distinctive ranking implications, is a natural extension and is left for future work. Two qualifications apply. Prospect theory supplies a precedent for the \emph{shape}, not for the choice of reference point; the case for zero is made separately below. And the theory concerns risky choice, whereas here the S-curve serves as a welfare-position metric; the borrowing is of a documented psychophysical regularity, not of the full decision-theoretic apparatus.

\subsection*{How much a negative value tells us about material welfare}

The natural objection to attenuation in the negative tail imagines two households in deep debt and asks why the gap between them should matter less than a gap near the origin. What a large negative value measures differs between income and wealth, so the two are taken in turn. For income the evidence is direct: \citet{hlasny_ceriani_verme_2022} find that observed negative disposable incomes arise predominantly from negative self-employment income and from taxes and contributions exceeding gross income, and that the households reporting them are often as well off materially as other households, whereas households at exactly zero income are typically among the deprived. The consumption literature concurs: households at the bottom of the income distribution report living standards far above what their incomes would suggest \citep{brewer_etheridge_odea_2017}.

The magnitude of a very negative income therefore carries less reliable information about material welfare than the magnitude of a positive one: the difference between $-100{,}000$ and $-50{,}000$ is more plausibly a difference in the accounting outcomes of business activity than a deprivation gap comparable to the one between $0$ and $10{,}000$. Compressing the negative tail keeps these weakly informative magnitudes from dominating the metric, an influence-bounding of the kind analysts otherwise seek through trimming or winsorising, with the cut-off replaced by the calibration $z$. The justification for the symmetric geometry is thus itself \emph{asymmetric}: the same shape rests on two rationales, the positive tail compressed because the marginal welfare significance of income diminishes, the negative tail because increasingly negative measured income is progressively less informative.

Much the same holds for net wealth, though less evidently. For some households the burden is real: debt service is a claim on future income, and a large obligation constrains consumption for years. But collateral is already netted out, so what remains is liabilities in excess of measured assets, concentrated among households early in the life cycle borrowing against future earnings and among owners in temporary negative equity; and the capacity to carry large secured debt generally reflects a lender's assessment of income capacity rather than deprivation. In both domains, then, the magnitude of a large negative value is a weak guide to material welfare, directly documented for income, more conjectural for wealth, where the case for compressing the tail leans correspondingly more on Proposition~\ref{prop:compression}. The region where the classical extrapolation of marginal-utility logic is least secure is the region the welfare scale de-emphasises.

\subsection*{Zero as origin, not as benchmark}

Zero is privileged in this construction, but as the \emph{origin} of the signed resource variable, the point where resources change sign, rather than as a welfare standard, and the transformation resolves most finely there, where the sign and small magnitude of resources are economically informative. The threshold, by contrast, is privileged only as a unit: nothing happens at $z$, sensitivity is already falling there, and the ordering of welfare positions is the ordering of incomes on both sides of it. The threshold fixes how far from zero the scale has lost half its discriminating power, and it earns its name because the number comes from an institutional line. That division of labour distinguishes it from reference-income approaches in the tradition of Zank \citeyearpar{zank_2007}, in which an externally chosen income level is normatively privileged and sensitivity is organised around it; reference-dependent variants within the same geometric family are a natural extension.

\begin{remark}[What the welfare scale does and does not assert]\label{rem:metric_not_ethics}
The grounds above concern the way incomes are mapped into welfare positions. The negative-tail behaviour is a statement about the metric: equal monetary changes at extreme values are assigned progressively less additional welfare-position distance. It is not the claim that a regressive transfer between two individuals with very negative incomes is unimportant; but a metric that fixes inequality rankings has normative consequences, and compressing a region of the income line is a decision to let gaps there count for less. The construction makes that decision in the scale, where a reader can see and weigh it. Nor do these grounds stand or fall together: a behavioural welfarist can adopt the scale on diminishing-sensitivity grounds alone, a data-oriented practitioner on informational grounds, and a sceptic of both may still accept it as the parsimonious resolution of a compression that no bounded all-real scale can avoid.
\end{remark}

\section{Statistical Inference}\label{sec:inference}

A practical advantage of the deterministic normalisation in \eqref{eq:spherical_gini} is that inference for the circular Gini is structurally simpler than for the standard Gini. Let $Y, Y'$ be independent draws from an income distribution $F$ on $\mathbb{R}$ and define the population functional
\[
\gamma(F, z) \;=\; \frac{1}{\pi}\, \mathbb{E}\,\bigl|\theta(Y) - \theta(Y')\bigr|, \qquad \theta(y) = 2\arctan(y/z).
\]
For an i.i.d.\ sample $Y_1, \ldots, Y_n$, the sample index satisfies $G_S = \frac{n-1}{n}\, U_n$, where
\[
U_n \;=\; \binom{n}{2}^{-1} \sum_{i < j} h(Y_i, Y_j), \qquad h(y_1, y_2) = \frac{|\theta(y_1) - \theta(y_2)|}{\pi},
\]
is a U-statistic of degree two with kernel bounded in $[0, 2)$.

\begin{proposition}[Asymptotic normality without moment conditions]\label{prop:inference}
Let $h_1(y) = \mathbb{E}\, h(y, Y')$ and $\zeta_1 = \mathrm{Var}\bigl(h_1(Y)\bigr)$. If $\zeta_1 > 0$, then
\[
\sqrt{n}\,\bigl(U_n - \gamma\bigr) \;\xrightarrow{d}\; \mathcal{N}(0,\, 4\zeta_1),
\]
and the same limit holds for $G_S$, since $G_S - U_n = -U_n/n = O_p(n^{-1})$. No moment conditions on $F$ are required: the kernel is bounded, so the result holds for arbitrarily heavy-tailed income distributions, including those with infinite variance or undefined mean, and for any sign pattern of incomes.
\end{proposition}

\begin{proof}
Boundedness of $h$ gives $\mathbb{E}\, h^2 < \infty$ for every $F$, so the classical Hoeffding decomposition applies \citep{hoeffding_1948}; see, e.g., \citet{vaart_1998}, Theorem 12.3. The variance of the H\'ajek projection is $4\zeta_1/n$, and the remainder is $o_p(n^{-1/2})$.
\end{proof}

A consistent plug-in variance estimator follows from the same structure. Set
\[
\widehat{h}_1(Y_i) \;=\; \frac{1}{n-1} \sum_{j \neq i} h(Y_i, Y_j), \qquad
\widehat{\zeta}_1 \;=\; \frac{1}{n} \sum_{i=1}^n \bigl(\widehat{h}_1(Y_i) - U_n\bigr)^2,
\]
and form the interval $U_n \pm q_{1-\tau/2} \cdot 2\sqrt{\widehat{\zeta}_1/n}$, where $q_{1-\tau/2}$ is the standard normal quantile at nominal size $\tau$ (the symbols $z$ and $\alpha$ being reserved here for the threshold and the severity parameter). In simulations with $n = 400$ and $z = 1$ over $5{,}000$ replications, the plug-in standard error tracks the sampling standard deviation to within about two per cent, and the nominal $95\%$ interval covers at $94.4\%$ for normal incomes with mean $1.5$ and unit variance ($6.7\%$ of draws negative) and at $94.5\%$ for standard Cauchy incomes, a design under which the standard Gini coefficient does not exist.

\begin{remark}[Degenerate configurations]
$\zeta_1 = 0$ requires the expected welfare distance $\mathbb{E}|\theta(y) - \theta(Y')|$ to be constant over $F$-almost every $y$, which occurs only in knife-edge cases (e.g., two atoms of equal mass); generic non-degenerate distributions have $\zeta_1 > 0$.
\end{remark}

\begin{remark}[Contrast with the standard Gini]
The standard Gini coefficient is the \emph{ratio} of a U-statistic to the sample mean. Standard plug-in asymptotic theory for it typically assumes a finite second moment, a delta-method linearisation, and a population mean bounded away from zero; reliable inference is delicate even in well-behaved samples \citep{davidson_2009}, and degrades exactly where the present framework is designed to operate, distributions with negative mass and small or negative means. The circular Gini's geometric normalisation $\pi$ is deterministic, so the ratio problem never arises.
\end{remark}

\begin{remark}[Estimated thresholds and survey design]\label{rem:estimated_z}
Proposition~\ref{prop:inference} treats $z$ as institutionally fixed and the sample as i.i.d. If $z$ is itself estimated from the sample, as a fraction of the median, an additional term enters the limit through $\partial\gamma/\partial z$ via the functional delta method; and survey data carry weights and a complex design. An estimated threshold also changes the functional being estimated, not only its sampling distribution (Remark~\ref{rem:endogenous_z}). Rather than derive the weighted, estimated-threshold limit, Section~\ref{sec:empirical} demonstrates the practical route: replicate weights supplied with the survey deliver a design-based standard error for the weighted index at a fixed and at an estimated threshold, holding the estimated threshold fixed across replicates isolates the contribution of its estimation, and the comparison with the plug-in formula above shows the design effect that the i.i.d. result omits.
\end{remark}

\section{Comparison with Standard Inequality Measures}\label{sec:comparison}

The circular and the standard Gini share the structure of an averaged pairwise distance and differ in the distance itself: geodesic arc length in the welfare space, bounded and saturating because sensitivity $\theta'(y)=2z/(z^2+y^2)$ declines with $|y|$, against absolute monetary difference, unbounded and linear. Because the geodesic depends on $z$, the circular Gini is threshold-sensitive where the standard Gini is not, and because it is bounded on the whole real line, negative incomes are admitted directly, where the standard Gini's interpretation breaks down once the mean is small or negative \citep{chen_tsaur_rhai_1982}.

Atkinson's measure is welfare-based and uses an isoelastic utility function, $u(y) = (y^{1-\epsilon} - 1)/(1-\epsilon)$ for $\epsilon \neq 1$ and $\log y$ for $\epsilon = 1$, monotone and diminishing but undefined at negative incomes, and at zero for $\epsilon \ge 1$. The present framework instead uses the arctan welfare scale $\theta(y) = 2\arctan(y/z)$, defined on all of $\mathbb{R}$, with diminishing sensitivity as $|y|$ increases, and parameterised by the threshold $z$. The roles are distinct: $\epsilon$ governs normative inequality aversion through the curvature of the social welfare function, whereas $z$ fixes the scale of the welfare metric, with zero as origin and $z$ as unit, and $G_S$ is not even monotone in it.

Transform-based practice for signed data is what the circular Gini most resembles in form. Common practice applies the inverse hyperbolic sine to income in whatever unit it is recorded, and that practice is unit-dependent: $\operatorname{asinh}(y)$ behaves like $\log(2y)$ for $|y|\gg1$ and like $y$ for $|y|\ll1$, so the currency unit fixes where compression sets in, and for amounts of $-10$, $2$, $30$ and $300$ million the Gini coefficient of $\operatorname{asinh}(y)$ is $0.863$ when the amounts are recorded in millions, so that the entries are $(-10,\,2,\,30,\,300)$, $0.797$ when they are recorded in thousands and $0.779$ when they are recorded in units, a spread of eight Gini points produced by the choice of unit; the regression literature has documented the same dependence at length \citep{bellemare_wichman_2020,aihounton_henningsen_2021,chen_roth_2024}, and the concave log-like map of \citet{ravallion_2017}, a hybrid of the hyperbolic sine and its inverse, has a fixed scale and the same property. A sophisticated user removes the objection at once by writing $\operatorname{asinh}(y/z)$ with $z$ an economically chosen scale that moves with the unit, and that version is jointly scale-invariant in the sense of Proposition~\ref{prop:scale_invariance}. The two constructions then differ in what is done with the scale. The circular scale is bounded, so the index is normalised by a constant and survives distributions whose transformed mean is zero or negative, and it has the sign-specific reading of Proposition~\ref{prop:signbound}; the Gini of $\operatorname{asinh}(y/z)$ is a ratio to a mean of transformed values, with no such bound. The two also answer the threshold differently. Because the circular scale saturates, the index vanishes at both ends of the $z$ range and has an interior maximum when all incomes are of one strict sign (Proposition~\ref{prop:threshold_sensitivity}). The Gini of $\operatorname{asinh}(y/z)$ has no such structure: as $z$ grows the transform becomes linear and the Gini approaches the Gini of $y$ itself, while as $z$ shrinks the pairwise differences become logarithmic but the additive term $\log(2/z)$ enters the mean in the Gini's denominator, so that for positive data the coefficient tends to zero rather than to the Gini of $\log y$; in the application of Section~\ref{sec:empirical} the profile rises monotonically between these limits and displays no interior maximum (Table~\ref{tab:cps_profile}). And the circular scale is the arc-length coordinate of a geometry, which is what supplies the half-sensitivity reading of the threshold and the aggregation result of Appendix~\ref{app:char}. The threshold-relative prosperity gap of \citet{kraay_et_al_2023}, which averages $z/y_i$, shares the joint homogeneity but is unbounded above and undefined at $y_i\le 0$, so that it must bottom-code the data; the circular Gini is bounded and needs no floor.

The threshold sensitivity of Proposition~\ref{prop:threshold_sensitivity} has a plain reading: with the threshold far above the income scale every income projects close to the South pole, with it far below every income of one strict sign projects close to the North pole, and in both cases pairwise distances shrink, so the index discriminates only when $z$ is of the same order as the resources being measured, which in the applications below is when the threshold is close to the median.

Finally, the lift-zonoid programme of \citet{koshevoy_mosler_1996} and \citet{mosler_2002}, the other developed geometric approach, starts from a different primitive, a convex body built from the distribution, and is at its most powerful in the multivariate setting, where that body carries the correlation structure across dimensions; the construction here is univariate, and its threshold calibration has no counterpart in a scale-invariant zonoid Gini, so a substantive comparison belongs with the multidimensional extension.

\section{Empirical Illustration}\label{sec:empirical}

The constructed examples give way here to harmonised microdata, drawn from the two databases of the LIS Cross-National Data Center: the Luxembourg Income Study for disposable income and the Luxembourg Wealth Study for net worth \citep{lis_database,lws_database}. For each country the most recent available wave is used, and two variables are computed at the person level: per-capita disposable income (household income divided by household size) and per-capita household net worth, total assets net of total liabilities, which is negative for indebted households. All statistics are population-weighted: with weights $w_i$ and $W=\sum_i w_i$, the reported index is
\begin{equation}\label{eq:weighted_gini}
G_{S,w}(y,z) \;=\; \frac{1}{\pi W^2}\sum_{i,j} w_i w_j\, d(y_i,y_j),
\end{equation}
and the relative thresholds are weighted medians. The circular Gini is reported under two threshold conventions that bracket the index's intended use, written $G_S^{\text{rel}}$ and $G_S^{\text{anc}}$ in the tables. The \emph{relative} threshold is defined from the positive part of each national distribution: both calibrations use the median of the positive part, which guarantees a strictly positive scale parameter under signed outcomes. For income the conventional $60$-percent multiplier from relative-poverty measurement is borrowed, and applied to the median of positive incomes so that income and wealth share the same positive-part rule; lacking an analogous conventional wealth line, the wealth calibration uses the median positive holding itself. Because $z$ then tracks the national resource scale, the index becomes a scale-free relative measure, comparable across countries in the manner of the standard Gini. The \emph{anchored} threshold instead fixes a single $z$ in common 2021 PPP dollars, $\$15{,}000$ for income and $\$50{,}000$ for net worth, applied using the LIS PPP conversion factors \citep{worldbank_icp_2021}, which combine each country's consumer price index for the survey year with the 2021 PPP conversion rate, so that survey-year nominal local currency is carried to 2021 price levels and to 2021 PPP dollars in a single step; this reads every country against one common line. Because the relative threshold is a statistic of the data, the cross-median guarantee of Proposition~\ref{prop:monetary} applies to $G_S^{\text{rel}}$ at the calibration reported (Remark~\ref{rem:endogenous_z}); the anchored threshold is fixed. Here ``anchored'' means fixed numerically across countries; it does not make $z$ the origin of the welfare scale, which remains zero. The two figures are illustrative round benchmarks rather than uniquely privileged welfare lines. The LIS and LWS estimates below are \emph{population-weighted descriptive statistics}: the theory of Section~\ref{sec:inference} assumes an unweighted i.i.d.\ U-statistic at a fixed threshold, whereas these estimates use survey weights and, under the relative convention, a threshold estimated from each country's median (Remark~\ref{rem:estimated_z}). The design-based inference that such estimates require is demonstrated in Section~\ref{sec:cps} on a survey that publishes replicate weights.

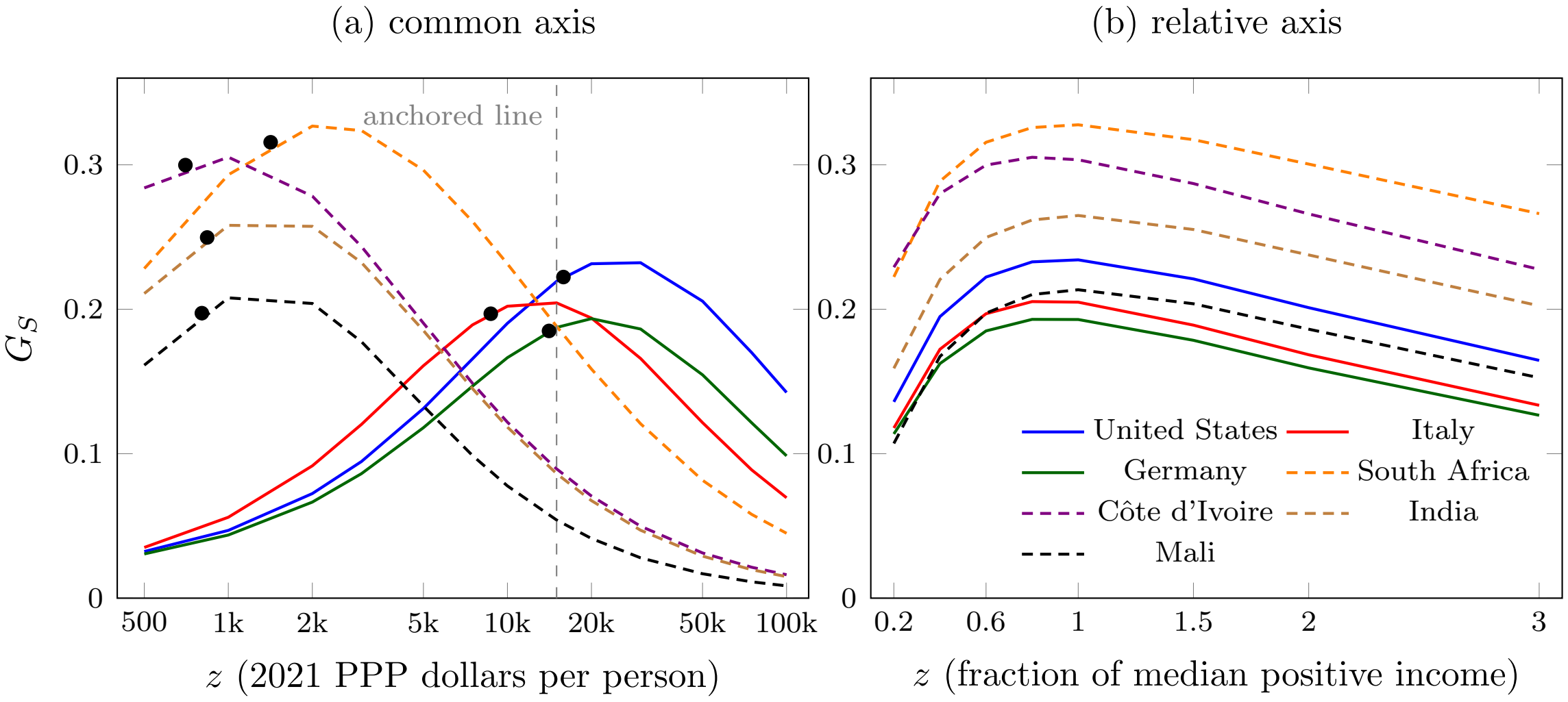
\begin{figure}[!htbp]
\centering
\begin{tikzpicture}
\begin{axis}[name=left, width=0.5\textwidth, height=0.4\textwidth, xmode=log, log basis x=10,
  xmin=400, xmax=120000, ymin=0, ymax=0.36,
  xlabel={$z$ (2021 PPP dollars per person)}, ylabel={$G_S$},
  xtick={500,1000,2000,5000,10000,20000,50000,100000}, xticklabels={500,1k,2k,5k,10k,20k,50k,100k},
  tick label style={font=\scriptsize}, label style={font=\small}, title style={font=\small}, title={(a) common axis},
  cycle list={{blue,thick},{red,thick},{black!60!green,thick},{orange,thick,densely dashed},{violet,thick,densely dashed},{brown,thick,densely dashed},{black,thick,densely dashed}}]
\addplot coordinates {(500,0.0323)(1000,0.0469)(2000,0.0724)(3000,0.0946)(5000,0.1313)(7500,0.1657)(10000,0.1903)(15000,0.2193)(20000,0.2315)(30000,0.2322)(50000,0.2056)(75000,0.1700)(100000,0.1424)};
\addplot coordinates {(500,0.0351)(1000,0.0560)(2000,0.0916)(3000,0.1203)(5000,0.1609)(7500,0.1892)(10000,0.2021)(15000,0.2044)(20000,0.1939)(30000,0.1659)(50000,0.1215)(75000,0.0888)(100000,0.0695)};
\addplot coordinates {(500,0.0306)(1000,0.0437)(2000,0.0665)(3000,0.0862)(5000,0.1180)(7500,0.1468)(10000,0.1665)(15000,0.1874)(20000,0.1935)(30000,0.1863)(50000,0.1546)(75000,0.1214)(100000,0.0985)};
\addplot coordinates {(500,0.2282)(1000,0.2931)(2000,0.3268)(3000,0.3237)(5000,0.2963)(7500,0.2608)(10000,0.2314)(15000,0.1882)(20000,0.1586)(30000,0.1207)(50000,0.0816)(75000,0.0580)(100000,0.0449)};
\addplot coordinates {(500,0.2840)(1000,0.3053)(2000,0.2783)(3000,0.2434)(5000,0.1904)(7500,0.1487)(10000,0.1218)(15000,0.0895)(20000,0.0707)(30000,0.0498)(50000,0.0313)(75000,0.0214)(100000,0.0162)};
\addplot coordinates {(500,0.2109)(1000,0.2581)(2000,0.2574)(3000,0.2323)(5000,0.1853)(7500,0.1450)(10000,0.1184)(15000,0.0862)(20000,0.0675)(30000,0.0470)(50000,0.0291)(75000,0.0197)(100000,0.0149)};
\addplot coordinates {(500,0.1613)(1000,0.2079)(2000,0.2040)(3000,0.1775)(5000,0.1330)(7500,0.0987)(10000,0.0777)(15000,0.0541)(20000,0.0413)(30000,0.0279)(50000,0.0169)(75000,0.0113)(100000,0.0085)};
\addplot[only marks, mark=*, mark size=1.8pt, black] coordinates {(15871,0.2223)(8717,0.1969)(14092,0.1850)(1418,0.3156)(702,0.2998)(840,0.2497)(804,0.1973)};
\draw[gray, dashed] (axis cs:15000,0) -- (axis cs:15000,0.36) node[pos=0.93, left, font=\scriptsize, gray] {anchored line};
\end{axis}
\begin{axis}[at={(left.east)}, anchor=west, xshift=0.6cm, width=0.5\textwidth, height=0.4\textwidth,
  xmin=0.1, xmax=3.1, ymin=0, ymax=0.36,
  xlabel={$z$ (fraction of median positive income)},
  xtick={0.2,0.6,1,1.5,2,3}, tick label style={font=\scriptsize}, label style={font=\small}, title style={font=\small}, title={(b) relative axis},
  legend style={font=\scriptsize, at={(0.98,0.03)}, anchor=south east, draw=none, fill=none}, legend columns=2,
  cycle list={{blue,thick},{red,thick},{black!60!green,thick},{orange,thick,densely dashed},{violet,thick,densely dashed},{brown,thick,densely dashed},{black,thick,densely dashed}}]
\addplot coordinates {(0.2,0.1359)(0.4,0.1949)(0.6,0.2223)(0.8,0.2328)(1.0,0.2342)(1.5,0.2210)(2.0,0.2011)(3.0,0.1646)};
\addplot coordinates {(0.2,0.1178)(0.4,0.1723)(0.6,0.1969)(0.8,0.2053)(1.0,0.2049)(1.5,0.1890)(2.0,0.1685)(3.0,0.1335)};
\addplot coordinates {(0.2,0.1137)(0.4,0.1624)(0.6,0.1850)(0.8,0.1930)(1.0,0.1929)(1.5,0.1785)(2.0,0.1594)(3.0,0.1266)};
\addplot coordinates {(0.2,0.2224)(0.4,0.2886)(0.6,0.3156)(0.8,0.3258)(1.0,0.3277)(1.5,0.3174)(2.0,0.3005)(3.0,0.2662)};
\addplot coordinates {(0.2,0.2291)(0.4,0.2800)(0.6,0.2998)(0.8,0.3052)(1.0,0.3035)(1.5,0.2870)(2.0,0.2660)(3.0,0.2276)};
\addplot coordinates {(0.2,0.1591)(0.4,0.2206)(0.6,0.2497)(0.8,0.2618)(1.0,0.2649)(1.5,0.2552)(2.0,0.2376)(3.0,0.2024)};
\addplot coordinates {(0.2,0.1071)(0.4,0.1673)(0.6,0.1973)(0.8,0.2102)(1.0,0.2135)(1.5,0.2038)(2.0,0.1862)(3.0,0.1526)};
\legend{United States, Italy, Germany, South Africa, C\^ote d'Ivoire, India, Mali}
\end{axis}
\end{tikzpicture}
\caption{Threshold profiles of the circular Gini, per-capita disposable income (LIS, most recent wave; United States 2024, Italy 2022, Germany 2022, South Africa 2023, C\^ote d'Ivoire 2015, India 2011, Mali 2024). Left: $z$ in 2021 PPP dollars per person, log scale; the dashed line is the anchored threshold of Table~\ref{tab:income}, and the dots mark each country's relative threshold ($60\%$ of the median positive income) on its own curve. Right: the same profiles with $z$ expressed as a fraction of each country's median positive income. Survey-weighted.}
\label{fig:profiles}
\end{figure}

Table~\ref{tab:income} reports per-capita disposable income for a selection of countries spanning the global range. Because data availability differs across countries, the latest usable waves are not synchronised in calendar time; the exercise is therefore a cross-country illustration rather than a contemporaneous international ranking. The relevant reference bound for these distributions is one half: it is the exact ceiling for non-negative data (Proposition~\ref{prop:signbound}), and negative mass is negligible here. Against it the values are not small: South Africa's $0.316$ stands at sixty-three per cent of what a positive-income distribution can attain, the United States at forty-four and Iceland at twenty-six. On the relative threshold the index preserves the broad ordering of the standard Gini while reweighting the lower tail, since a given income gap counts for more in welfare distance the closer it sits to the origin. The relative and anchored conventions diverge sharply: at the illustrative \$15{,}000 benchmark their rank correlation across the $53$ countries with a usable PPP match is only $0.21$. Against a common PPP line, countries whose incomes lie far below it register small welfare-distance dispersion relative to that common scale: Mali, India, and C\^ote d'Ivoire record the three lowest anchored values in the sample, $G_S^{\text{anc}}$ of $0.05$--$0.09$, even though on the relative measure C\^ote d'Ivoire ranks second of $54$, India eighth, and Mali above the median. When incomes are small relative to the common benchmark, observations are compressed into a relatively short segment of the welfare scale. The two conventions answer different questions, and Figure~\ref{fig:profiles} and Table~\ref{tab:anchored_reading} below say what the difference consists of.

\begin{table}[!htbp]
\centering
\begin{tabular}{lccc}
\toprule
Country (year) & Standard Gini & $G_S^{\text{rel}}$ & $G_S^{\text{anc}}$ \\
\midrule
South Africa (2023) & 0.673 & 0.316 & 0.188 \\
C\^ote d'Ivoire (2015) & 0.607 & 0.300 & 0.090 \\
Palestine (2023) & 0.511 & 0.278 & 0.165 \\
Colombia (2023) & 0.543 & 0.270 & 0.173 \\
India (2011) & 0.519 & 0.250 & 0.086 \\
Israel (2022) & 0.386 & 0.224 & 0.228 \\
United States (2024) & 0.418 & 0.222 & 0.219 \\
Mexico (2024) & 0.432 & 0.211 & 0.156 \\
Italy (2022) & 0.354 & 0.197 & 0.204 \\
Mali (2024) & 0.385 & 0.197 & 0.054 \\
Germany (2022) & 0.339 & 0.185 & 0.187 \\
Norway (2022) & 0.275 & 0.153 & 0.148 \\
Czechia (2023) & 0.260 & 0.141 & 0.152 \\
Iceland (2017) & 0.260 & 0.132 & 0.129 \\
\bottomrule
\end{tabular}
\caption{Per-capita disposable income (LIS), selected countries, most recent usable wave. Standard Gini and circular Gini under the relative threshold ($z=60\%$ of the national median positive income, $G_S^{\text{rel}}$) and the anchored threshold ($z=\$15{,}000$ PPP, $G_S^{\text{anc}}$). Rows ordered by $G_S^{\text{rel}}$. All reported figures are survey-weighted; the subscript $w$ of \eqref{eq:weighted_gini} is suppressed in the table headings. Across the $53$ countries with a usable PPP match the rank correlation between the two conventions is $0.21$; Figure~\ref{fig:profiles} and Table~\ref{tab:anchored_reading} show the profiles and the resource levels for seven of these countries.}
\label{tab:income}
\end{table}

The framework's distinctive payoff appears in wealth, where negative values reach a substantial share of the population. Table~\ref{tab:wealth} reports per-capita net worth. In the Nordic countries the share of individuals in households with negative net worth, debts exceeding assets, reaches $16\%$ in Norway, $18\%$ in Denmark, and $27\%$ in Sweden. For the standard Gini these observations are a problem: once negatives are present the coefficient loses its $[0,1]$ anchoring, and the analyst must choose whether to retain the observations or impose a correction. The three conventional treatments, keeping the negatives, dropping them, or flooring them at zero, are far from innocuous. In Sweden the standard Gini reads $0.84$ if negatives are kept but $0.66$ if they are dropped, a swing of nearly nineteen Gini points produced entirely by the treatment of a quarter of the sample; the swing is $0.13$ in Denmark and $0.10$ in Norway. Which figure one reports is a decision about the sample that the data do not settle \citep{hlasny_ceriani_verme_2022}. All three columns apply the ordinary relative Gini in its population-weighted form, $G_w = \bigl(2\bar y_w W^2\bigr)^{-1}\sum_{i,j} w_i w_j |y_i-y_j|$ with $\bar y_w = W^{-1}\sum_i w_i y_i$, unmodified; they differ only in which observations enter it. In these samples the mean net worth remains positive throughout, so every reported value is well defined and none exceeds unity; the largest is $0.879$ for South Africa. The renormalised Ginis of \citet{raffinetti_2015} and \citet{de_battisti_2019} address the range by changing the denominator and keep the monetary metric, so they settle the range question and remain blind to the location of gaps. The column $G^{|y|}$ of Table~\ref{tab:wealth} normalises the Gini mean difference by twice the mean absolute holding, which restores the unit range in the presence of negative values: it lowers Sweden from $0.843$ to $0.757$ and Denmark from $0.867$ to $0.793$, lowers Norway by $0.04$ and moves every other country by less than $0.02$, and ranks the $23$ countries almost exactly as the keep column does (rank correlation $0.993$; $0.852$ with the circular Gini, against $0.864$ for the keep column). The circular Gini removes the \emph{preprocessing} decision: computed once on the raw data, negatives included, it returns a single bounded value (column $G_S^{\text{rel}}$), $0.44$ for Sweden, $0.46$ for Denmark and $0.41$ for Norway, with no rule to choose and no possibility of exceeding one. The framework relocates the normative choice: a preprocessing convention about which observations to retain is replaced by an explicit calibration, which the profile of Proposition~\ref{prop:threshold_sensitivity} reports in full. This is the case the income data could not make, because disposable income carries almost no negative mass; it is the natural home of an index built to admit negative achievements, on the understanding that the informational case for compressing the negative tail is more direct for income than for wealth (Section~\ref{sec:foundations}).

The anchored column adds a second reading, and its pattern mirrors the income results. Among the high-income countries the two conventions stay within $0.07$ of one another, since a median positive holding of the same order as the \$50{,}000 line places the population on much the same stretch of the welfare circle. They separate elsewhere: Mexico falls from $0.390$ to $0.190$, South Africa from $0.387$ to $0.196$, and India from $0.347$ to $0.213$. Against the common \$50{,}000 PPP benchmark, much of these distributions is compressed into a narrower region of the welfare scale.

\begin{table}[!htbp]
\centering
\begin{tabular}{lccccccc}
\toprule
 & & \multicolumn{4}{c}{Standard Gini} & \multicolumn{2}{c}{Circular Gini} \\
\cmidrule(lr){3-6}\cmidrule(lr){7-8}
Country (year) & \% neg. & keep & drop & floor & $G^{|y|}$ & $G_S^{\text{rel}}$ & $G_S^{\text{anc}}$ \\
\midrule
Sweden (2005) & 26.9 & 0.843 & 0.657 & 0.749 & 0.757 & 0.442 & 0.425 \\
Denmark (2022) & 18.0 & 0.867 & 0.740 & 0.787 & 0.793 & 0.457 & 0.461 \\
Norway (2022) & 15.9 & 0.739 & 0.636 & 0.693 & 0.700 & 0.405 & 0.470 \\
Finland (2019) & 9.5 & 0.677 & 0.628 & 0.663 & 0.666 & 0.379 & 0.405 \\
United States (2022) & 8.4 & 0.855 & 0.833 & 0.847 & 0.848 & 0.417 & 0.431 \\
Germany (2017) & 7.6 & 0.735 & 0.696 & 0.719 & 0.721 & 0.395 & 0.424 \\
Spain (2022) & 6.2 & 0.693 & 0.668 & 0.689 & 0.690 & 0.361 & 0.377 \\
Canada (2023) & 5.5 & 0.658 & 0.632 & 0.652 & 0.653 & 0.367 & 0.380 \\
Luxembourg (2021) & 4.9 & 0.674 & 0.653 & 0.670 & 0.671 & 0.356 & 0.363 \\
Mexico (2019) & 4.4 & 0.769 & 0.750 & 0.761 & 0.762 & 0.390 & 0.190 \\
Australia (2020) & 4.1 & 0.662 & 0.642 & 0.657 & 0.658 & 0.362 & 0.376 \\
South Africa (2017) & 2.1 & 0.879 & 0.869 & 0.872 & 0.873 & 0.387 & 0.196 \\
India (2018) & 2.0 & 0.682 & 0.668 & 0.675 & 0.676 & 0.347 & 0.213 \\
Italy (2022) & 1.0 & 0.635 & 0.631 & 0.635 & 0.635 & 0.331 & 0.340 \\
Slovakia (2021) & 0.6 & 0.511 & 0.508 & 0.511 & 0.511 & 0.287 & 0.289 \\
\bottomrule
\end{tabular}
\caption{Per-capita household net worth (LWS), selected countries, most recent usable wave. ``\% neg.'' is the share of individuals in households with negative net worth. The standard Gini is shown under three negative-value treatments (keep, drop, floor at zero); the circular Gini is shown at the relative threshold ($z=$ national median positive net worth, $G_S^{\text{rel}}$) and at the anchored threshold ($z=\$50{,}000$ PPP, $G_S^{\text{anc}}$), each computed once on the raw data. Rows ordered by negative share. The ``drop'' column removes negative holdings only, retaining zeros; $G^{|y|}$ is the Gini mean difference divided by twice the mean absolute holding, computed on all observations. The treatment-induced spread in the standard Gini is largest in Sweden ($0.19$) and is generally smaller where the negative share is small, falling below $0.01$ in Slovakia; neither circular Gini requires any negative-value preprocessing; none reaches one half, the value that only polarisation across zero can produce (Proposition~\ref{prop:signbound}). Across the $23$ LWS countries with usable net-worth data, and at the illustrative \$50{,}000 benchmark, the rank correlation between the two threshold conventions is $0.67$.}
\label{tab:wealth}
\end{table}

The income rank correlation of $0.21$ (Table~\ref{tab:income}) is the clearest evidence for reading the index as a profile, and Figure~\ref{fig:profiles} shows what the profiles look like for seven countries that span the global income range. On the common PPP axis (left panel) every curve has the hump of Proposition~\ref{prop:threshold_sensitivity}, but the humps sit in different places: the United States and Germany peak between \$20,000 and \$30,000, Italy at \$15,000, South Africa at \$2,000, and C\^ote d'Ivoire, India and Mali between \$1,000 and \$2,000, which is where each country's own resources are. The curves cross, and the anchored line at \$15,000 falls to the right of the poor countries' peaks and to the left of the rich countries': South Africa lies above the United States at every threshold below about \$12,000 and below it at every threshold above, and C\^ote d'Ivoire passes below Germany near \$7,500. On the relative axis (right panel) the seven profiles almost coincide in position, peaking at $80$ to $100$ per cent of the median positive income in every country, so the regime in which the index is most discriminating is the one in which the threshold is of the same order as typical resources. The same hump appears for net worth, where for US per-capita wealth the lens peaks near half the median positive holding.

Table~\ref{tab:anchored_reading} says what the reversal between the two conventions consists of. C\^ote d'Ivoire has the second-highest relative value of the $54$ countries, $0.300$, and an anchored value of $0.090$, below Germany's $0.187$ at a relative value of $0.185$. The reversal is driven by the level of resources, and it occurs despite the more unequal shape. The Ivorian median is \$1,106 per person, seven per cent of the common line; $98.6$ per cent of the population lies below the line and $87$ per cent below a quarter of it, so almost the whole distribution occupies the arc between the South pole and $u=0.25$, a sixth of the positive arc, on which no shape could produce much dispersion. The shape is in fact the more unequal one: the top decile receives $48$ per cent of income against $26$ per cent in Germany, and moving the threshold from \$15,000 to C\^ote d'Ivoire's own relative line of \$702, which is what reading the country against its own scale does, raises the index from $0.090$ to $0.300$. The relative index asks how dispersed a population is relative to its own resources; the anchored index asks how dispersed it is on a scale on which the common line is the unit, which is the question a global poverty or convergence analysis asks, and on that scale a population whose incomes are all small fractions of the unit is close together as well as poor. An anchored value is therefore a statement about welfare positions relative to a global standard and should be read with the level that produced it, which is why the table reports the median and the share below the line beside it.

\begin{table}[!htbp]
\centering
\begin{tabular}{lrrrrcc}
\toprule
Country (year) & \shortstack{median\\(PPP \$)} & \shortstack{\% below\\\$15,000} & \shortstack{\% below\\\$3,750} & \shortstack{top decile\\share (\%)} & $G_S^{\text{rel}}$ & $G_S^{\text{anc}}$ \\
\midrule
United States (2024) & 26,325 & 23.7 & 2.2 & 30.8 & 0.222 & 0.219 \\
Germany (2022) & 23,344 & 21.5 & 2.2 & 26.3 & 0.185 & 0.187 \\
Italy (2022) & 14,494 & 52.5 & 4.0 & 26.2 & 0.197 & 0.204 \\
South Africa (2023) & 2,307 & 91.7 & 65.8 & 53.8 & 0.316 & 0.188 \\
India (2011) & 1,386 & 99.0 & 85.5 & 40.2 & 0.250 & 0.086 \\
Mali (2024) & 1,339 & 99.9 & 92.7 & 29.2 & 0.197 & 0.054 \\
C\^ote d'Ivoire (2015) & 1,106 & 98.6 & 87.4 & 48.4 & 0.300 & 0.090 \\
\bottomrule
\end{tabular}
\caption{Reading the anchored index: per-capita disposable income in 2021 PPP dollars (LIS, survey-weighted). The median is that of the whole distribution; the shares are of persons below the anchored line of \$15,000 and below a quarter of it; the top-decile share is the share of total income received by the top tenth of persons. $G_S^{\text{rel}}$ and $G_S^{\text{anc}}$ as in Table~\ref{tab:income}.}
\label{tab:anchored_reading}
\end{table}

\subsection{An institutional calibration: the official United States poverty line}\label{sec:cps}

The thresholds used so far are illustrative, and none of them is institutional: the median of positive holdings is a statistic of the data, and the PPP benchmarks are round numbers. The construction's claim is that the unit of the welfare scale should be a standard that institutions actually apply, so the claim should be tested on one. The Current Population Survey Annual Social and Economic Supplement provides it. For every family the survey records money income $y_i$ and the official poverty threshold $z_i^{\mathrm{OPM}}$ for that family's size and composition, and the official poverty rate is the share of persons whose family income falls below their own threshold. Because the official standard is a schedule of thresholds and not a single monetary line, the resource variable is the income-to-needs ratio $u_i = y_i/z_i^{\mathrm{OPM}}$, the achievement that the official measure itself compares with one, and the index of Section~\ref{sec:indices} is applied to the distribution of $u$ with a common calibration $k$: $G_S(u,k)$ at $k=1$ reads every family against its own official threshold, at $k=2$ against twice that threshold, and so on. Nothing in the theory changes, since $u$ is a scalar resource like any other and $k$ is its common threshold; what the official standard supplies is the unit in which $u$ is measured. Unlike the per-capita variable used for LIS and LWS, the ratio is equivalised, with the official threshold schedule as the equivalence scale. The data are the 2026 supplement (income year 2025), the latest release at the time of writing, restricted to the poverty universe and weighted by person weights, giving $134{,}555$ persons; the weighted share with $u<1$ is $10.2$ per cent, the official poverty rate for that year, negative family income is held by $0.03$ per cent of persons and zero income by $1.7$ per cent, the weighted median income-to-needs ratio is $3.76$, and the standard Gini of the ratio is $0.470$ whether negatives are kept or dropped.

\begin{table}[!htbp]
\centering
\small
\begin{tabular}{lccccc|c}
\toprule
& \multicolumn{5}{c|}{Bounded scales, $f'(1)/f'(0)=\tfrac12$} & \\
$k$ & arctan & tanh & algebraic & erf & $p=3$ & \shortstack{Gini of\\$\operatorname{asinh}(u/k)$} \\
\midrule
0.5 & 0.149 & 0.087 & 0.117 & 0.078 & 0.099 & 0.199 \\
0.75 & 0.181 & 0.118 & 0.153 & 0.104 & 0.130 & 0.223 \\
1 & 0.204 & 0.151 & 0.185 & 0.133 & 0.160 & 0.241 \\
1.5 & 0.235 & 0.208 & 0.232 & 0.189 & 0.210 & 0.271 \\
2 & 0.253 & 0.252 & 0.264 & 0.237 & 0.249 & 0.293 \\
3 & 0.265 & 0.304 & 0.294 & 0.300 & 0.295 & 0.326 \\
4 & 0.263 & 0.325 & 0.301 & 0.329 & 0.314 & 0.350 \\
6 & 0.243 & 0.321 & 0.287 & 0.336 & 0.312 & 0.381 \\
8 & 0.220 & 0.299 & 0.263 & 0.316 & 0.291 & 0.400 \\
\bottomrule
\end{tabular}
\caption{Inequality of income-to-needs positions, CPS ASEC 2026 (income year 2025), person-weighted, poverty universe. Each column is the Gini mean difference of $f(u/k)$ divided by its population-average supremum, for the circular scale $f=2\arctan$ and four alternative bounded odd scales calibrated so that sensitivity halves at $u/k=1$: $\tanh(cu)$ with $c=\log(1+\sqrt2)$, $cu/\sqrt{1+c^2u^2}$ with $c=\sqrt{2^{2/3}-1}$, $\operatorname{erf}(cu)$ with $c=\sqrt{\log 2}$, and the polynomial-tail scale $\int_0^u(1+|s|^3)^{-1}ds$. The last column is the ordinary Gini coefficient of $\operatorname{asinh}(u/k)$. The calibration $k$ is in multiples of the official poverty standard, so the row $k=1$ is the standard itself.}
\label{tab:cps_profile}
\end{table}

Table~\ref{tab:cps_profile} reports the circular Gini as the calibration $k$ sweeps from half the official standard to eight times it. At the standard itself the index is $0.204$, forty-one per cent of the one-half bound that Proposition~\ref{prop:signbound} gives for non-negative data and that the sample's negligible negative mass makes the relevant reference; the profile rises to a maximum of $0.265$ at three times the standard, which is close to the median income-to-needs ratio, and falls thereafter. Proposition~\ref{prop:threshold_sensitivity} requires the decline at large $k$, since the index vanishes as $k$ grows; the shape at small $k$ is an empirical finding here, because the sample contains zero and a few negative incomes, for which the small-$k$ limit is positive rather than zero. The same table answers the question left open in Section~\ref{sec:foundations}, whether the arctangent is doing work that another bounded scale would not. Under the four alternative scales, each calibrated to the same half-sensitivity point and normalised by the same rule, the levels differ, as they must when the scales differ in their tails, and the maximum shifts from three to between four and six times the standard, because scales with faster tail decay lose discriminating power sooner and need a larger unit to reach the same stretch of the distribution. What does not change is the message: every profile is hump-shaped with an interior maximum near the median position, and at the official standard the ranking of the fifty states and the District of Columbia by the circular Gini of their own residents' income-to-needs ratios has a Spearman correlation of $0.985$ to $0.990$ with the ranking under each alternative scale (Kendall $\tau$ between $0.91$ and $0.94$), against $0.763$ with the ranking by the standard Gini of the same ratio. In this application, the choice among calibrated bounded scales is quantitatively less consequential than the choice between a bounded calibrated scale and the standard Gini; the one state that moves by as many as nine places under some alternatives is Connecticut, whose upper tail is where the scales differ most. The last column shows the strongest transform-based competitor, the Gini of $\operatorname{asinh}(u/k)$, unit-free once the official standard is its scale. In this application it rises monotonically from $0.199$ at half the standard to $0.400$ at eight times it, on its way toward the Gini of $u$ itself, $0.470$, and displays no interior maximum (Section~\ref{sec:comparison} gives the two limits); its dependence on $k$ records which limit one is closer to, and there is no ceiling against which a value can be read.

The same exercise across countries confirms the reading on both databases. Recomputing the five scales at the relative threshold on the most recent wave of each of the $54$ LIS countries, the rankings under the four alternative scales have Spearman correlations of $0.976$ to $0.995$ with the arctangent ranking (Kendall $\tau$ from $0.88$ to $0.95$), against $0.948$ for the standard Gini, whose three negative-value conventions agree with one another at $0.997$ or better because disposable income carries almost no negative mass. On the $23$ LWS countries, where negative mass is substantial, the four alternatives stay at $0.946$ to $0.992$ with the arctangent (Kendall $\tau$ from $0.85$ to $0.96$), whereas the standard Gini's agreement with it depends on what is done with the negatives, $0.864$ keeping them, $0.682$ dropping them and $0.846$ flooring them, and the keep and drop conventions agree with each other only at $0.893$. On wealth the choice among calibrated bounded scales is therefore a smaller decision than the choice of a negative-value convention for the Gini. Every LIS value under every scale lies below one half, and on LWS the three countries with the largest negative shares, Denmark, Sweden and Norway, cross one half under some of the alternative scales (all four for Denmark and Sweden, two for Norway) but not under the arctangent, a reminder that the ceiling of Proposition~\ref{prop:signbound} is a property of every bounded odd scale and that where a country stands relative to it depends on the scale's tails. Rankings are therefore robust to the choice of calibrated scale; levels are not, as the spread from $0.133$ to $0.204$ at the official standard in Table~\ref{tab:cps_profile} shows, and nor is a country's position relative to one half, so that comparisons of levels across scales, and statements about crossing one half, must name the scale.

\begin{table}[!htbp]
\centering
\begin{tabular}{lccc}
\toprule
& Estimate & \shortstack{Design-based\\s.e.} & \shortstack{i.i.d.\ plug-in\\s.e.} \\
\midrule
Circular Gini, official standard ($k=1$) & 0.2042 & 0.0012 & 0.0007 \\
Circular Gini, $k=60\%$ of median, re-estimated & 0.2582 & 0.0009 & \\
Circular Gini, $k=60\%$ of median, held fixed & 0.2582 & 0.0009 & 0.0005 \\
Standard Gini, negatives kept & 0.4705 & 0.0024 & \\
Standard Gini, negatives dropped & 0.4703 & 0.0024 & \\
\bottomrule
\end{tabular}
\caption{Design-based inference, CPS ASEC 2026 (income year 2025). Standard errors from the survey's $160$ Fay-adjusted balanced repeated replicate weights, $\widehat{\mathrm{Var}} = \tfrac{4}{160}\sum_{r}(\hat G_r-\hat G)^2$, with the relative threshold either re-estimated within each replicate or held at its full-sample value of $2.26$ times the official standard. The standard Gini rows refer to the same income-to-needs ratio. The i.i.d.\ plug-in standard error is the weighted analogue of the estimator of Section~\ref{sec:inference} at a fixed threshold.}
\label{tab:cps_se}
\end{table}

Table~\ref{tab:cps_se} closes the gap between the inference of Section~\ref{sec:inference} and the estimates a survey user actually reports. The supplement publishes $160$ Fay-adjusted balanced repeated replicate weights, and replicating the full computation within each set, including the re-estimation of the relative threshold where it is estimated, gives a design-based standard error at negligible cost. At the official standard the design-based standard error of the circular Gini is $0.0012$ ($0.00121$), against $0.0007$ ($0.00068$) from the i.i.d.\ plug-in formula, a design effect of about $3.2$ in the variance that the i.i.d.\ theory has no way of seeing. At the estimated relative threshold the design-based standard error is $0.0009$ whether the threshold is re-estimated within each replicate ($0.00087$) or held at its full-sample value ($0.00091$), so in this application re-estimating the threshold slightly reduces the estimated standard error, the net of the estimation component and its covariance with the index; the design effect at that threshold is again about $3.2$. The standard Gini of the same ratio has a design-based standard error of $0.0024$, so that in proportion to the estimate the two indices are estimated with similar precision; the advantage of the bounded kernel is a limit theorem that holds without moment conditions, which for net worth is the relevant guarantee. Everything in the two tables is reproducible from the public-use files with the script included in the replication package described in the data availability statement.

The three applications also suggest how the index is best reported. Because the calibration moves country rankings substantially, the natural object to publish is the profile $z \mapsto G_S(y,z)$ over a defended range of thresholds, with any single figure identified as one reading of it and read against the ceiling that the sign pattern of the data allows; where an institutional standard exists, as in the United States, that standard is the natural unit of the range.

\section{Conclusion}\label{sec:conclusion}

This paper has measured inequality as the Gini mean difference of welfare positions, with incomes normalised by a threshold and placed on a punctured circle by stereographic projection. The choice of welfare space fixes everything else: the index admits all real incomes, is bounded with a ceiling of one half on data of a single sign, records where a gap sits relative to the threshold, and satisfies the Pigou--Dalton principle in welfare positions and, for transfers across the median at a fixed threshold, in money, but not within one side of the median, so it is not Lorenz-consistent in income space. On United States income-to-needs data calibrated to the official poverty standard, and across the LIS and LWS countries, rankings are highly robust to replacing the arctangent with other bounded scales sharing the same calibration, while levels and the position of a country relative to the one-half bound are not; design-based standard errors are available from the survey's own replicate weights. The index is a complement to the standard measures, with its normative commitments stated explicitly: how much a marginal unit of income counts at each point of the line, including below zero, is a decision the scale makes in the open.

Two extensions remain open. One is a deeper applied programme building on the cross-national evidence of Section~\ref{sec:empirical}: systematic country re-rankings under each threshold convention, robustness to the equivalence scale and to the anchored line, a circular Lorenz dominance criterion to complement the scalar index, and the evolution of the measure over time, particularly for net worth, where the negative-mass problem is most acute. The other is to carry the welfare-space approach to other distributional problems and to multidimensional achievements, where the intrinsic curvature of a spherical welfare space would interact with the correlation structure of deprivations across dimensions.

\section*{Data availability}
The constructed examples are reported in full within the paper. The United States application uses the public-use files of the Current Population Survey Annual Social and Economic Supplement, which are freely available from the Census Bureau; the script that reproduces Tables~\ref{tab:cps_profile} and \ref{tab:cps_se} is part of the replication package. The cross-national illustration uses microdata from the Luxembourg Income Study (LIS) and Luxembourg Wealth Study (LWS) Databases, accessed through the LISSY remote-execution system under the terms of the LIS user agreement. These microdata are the property of the LIS Cross-National Data Center and cannot be redistributed by the author; access is available directly from LIS to registered users. The complete replication package (LISSY job scripts, verification code for every analytic and empirical claim, full-results tables for all 54 LIS and 23 LWS countries, variable construction, and threshold definitions) is available from the author and will be deposited in a public repository on publication.

\appendix
\section{Characterisation of the aggregation step}\label{app:char}

This appendix shows that, conditional on the circular geometry, additive pairwise aggregation, homogeneity of pair contributions and a polarisation normalisation together characterise the class $I_\alpha$ within the additive pairwise-distance family.

Let $P(y, z)$ denote an inequality index defined for income vectors $y \in \mathbb{R}^n$ of arbitrary length and threshold $z > 0$, and let $d(y_i, y_j)$ be the geodesic distance \eqref{eq:circumferential_distance}.

\begin{theorem}[Characterisation within the additive pairwise-distance class]\label{thm:char}
Fix the circular geometry of Section~\ref{sec:geometry}. Suppose $P(y, z)$ satisfies:
\begin{enumerate}
 \item[(B1)] \emph{Anonymity}: $P$ is invariant under permutations of $y$;
 \item[(B2)] \emph{Replication invariance}: $P$ is unchanged when the distribution is replicated;
 \item[(B3)] \emph{Continuity}: $P$ is continuous in $y$;
 \item[(B4)] \emph{Pairwise geodesic-distance principle}: there exists a function $\phi$, depending on $z$ but not on $y$, such that
 \[
 P(y, z) \;=\; \frac{1}{n^2} \sum_{i,j} \phi\bigl(d(y_i, y_j)\bigr);
 \]
 that is, the index aggregates additively over ordered pairs, and the contribution of a pair depends on incomes only through their geodesic distance.
\end{enumerate}
and, in addition,
\begin{enumerate}
 \item[(B5)] \emph{Scale homogeneity in distance}: $\phi$ is positively homogeneous of degree $\alpha \geq 1$, i.e.\ $\phi(\lambda d) = \lambda^\alpha \phi(d)$ for every $\lambda > 0$ and every $d$ with $\lambda d \in [0, 2\pi)$, and
 \item[(B6)] \emph{Polarisation normalisation}: $P \to 1$ in the polarised limit in which half the population tends to $-\infty$ and half to $+\infty$,
\end{enumerate}
then $P(y, z) = I_\alpha(y, z)$, which in turn satisfies (B1)--(B3).
\end{theorem}

\begin{proof}
Under (B4), first note that (B5) at $d=0$ gives $\phi(0) = \lambda^\alpha \phi(0)$ for every $\lambda>0$, hence $\phi(0)=0$. For $x>0$, taking $d=1$ and $\lambda=x$ gives $\phi(x) = x^\alpha \phi(1) \equiv C x^\alpha$, with $C = \phi(1)$. Substituting into (B4),
\[
P(y, z) \;=\; \frac{C}{n^2} \sum_{i,j} d(y_i, y_j)^\alpha.
\]
In the polarised limit of (B6) with $n$ even, the normalised distance $d_{ij}/(2\pi) \to 1$ for the $n^2/2$ ordered cross pairs and $\to 0$ for the within-group pairs, so $P \to C (2\pi)^\alpha / 2$. Imposing $P \to 1$ gives $C = 2 (2\pi)^{-\alpha}$, hence
\[
P(y, z) \;=\; \frac{2}{n^2} \sum_{i,j} \left(\frac{d(y_i, y_j)}{2\pi}\right)^{\!\alpha} \;=\; I_\alpha(y, z).
\]
Identification rests on (B4)--(B6) alone. Anonymity, replication invariance and continuity are then properties of the resulting class rather than restrictions used to obtain it; they are recorded because they rule out identity-dependent or population-size-dependent readings of (B4). The degree restriction $\alpha \geq 1$ in (B5) is what makes the resulting $P$ a bounded index: without it the normalisation (B6) can still be imposed in the polarised limit, but the resulting functional exceeds one elsewhere (Remark~\ref{rem:alpha_range}).
\end{proof}

\begin{remark}
The result characterises a class within the additive pairwise-distance family, not the circular geometry itself. Axiom (B4) already imposes additive aggregation of pairwise geodesic distances, and (B5) already imposes a power functional form; the substantive normative decision, the arctangent geometry, is made before the axioms are applied, not by them. What the theorem establishes is that once that decision is taken, the standard consistency and aggregation requirements leave exactly one degree of freedom, the severity parameter $\alpha$. Characterising the geometry itself from primitives is a different exercise and lies beyond the scope of this paper. The standard Gini provides a contrast rather than another member of this class: its numerator aggregates monetary pairwise distances, but its normalisation by $2\bar y$ depends on the full income vector, so it falls outside the pairwise-distance principle (B4) as stated.
\end{remark}

\end{document}